\documentclass[acmsmall,screen,nonacm]{acmart}
\usepackage[normalem]{ulem}
\usepackage{amsmath}
\usepackage{algpseudocode}
\usepackage{xspace}
\usepackage{tikz}
\usepackage{booktabs}
\usepackage{makecell}
\usepackage{multirow}
\usepackage{graphicx}
\usepackage{subcaption}
\usepackage{tabularx}
\usepackage{algpseudocode}
\usetikzlibrary{matrix,decorations.pathreplacing}

\newcommand{\proj}{\textsc{PercepTune}\xspace}

 \AtBeginDocument{%
  }

\setcopyright{acmlicensed}
\copyrightyear{2027}
\acmYear{2027}
\acmDOI{XXXXXXX.XXXXXXX}

\acmISBN{}

\begin{document}

\title[\textsc{PercepTune}: Human-Perception--Guided Code Search for Graphics Programming]{\proj: Human-Perception--Guided Code Search for Graphics Programming}
\author{Ethan Chen}
\affiliation{%
  \institution{University of Rochester}
  \department{Computer Science}
  \city{Rochester}
  \state{New York}
  \country{USA}}
\email{echen48@ur.rochester.edu}

\author{Frank Yang}
\affiliation{%
  \institution{Meta}
  \city{San Francisco}
  \state{California}
  \country{USA}}
\email{lfy@meta.com}

\author{Jiwon Chang}
\affiliation{%
  \institution{University of Rochester}
  \city{Rochester}
  \state{New York}
  \country{USA}}
\email{jchang38@cs.rochester.edu}

\author{Alexandre Chapiro}
\affiliation{%
  \institution{Meta}
  \city{San Francisco}
  \state{California}
  \country{USA}}
\email{achapiro@meta.com}

\author{Yuhao Zhu}
\affiliation{%
  \institution{University of Rochester}
  \city{Rochester}
  \state{New York}
  \country{USA}}
\email{yzhu@rochester.edu}

\newcommand{\website}[1]{{\tt #1}}
\newcommand{\program}[1]{{\tt #1}}
\newcommand{\benchmark}[1]{{\it #1}}
\newcommand{\fixme}[1]{{\textcolor{red}{\textit{#1}}}}

\newcommand*\circled[2]{\tikz[baseline=(char.base)]{
            \node[shape=circle,fill=black,inner sep=1pt] (char) {\textcolor{#1}{{\footnotesize #2}}};}}

\ifx\figurename\undefined \def\figurename{Figure}\fi
\renewcommand{\figurename}{Fig.}
\newcommand{\figline}{{\vspace*{.05in}\hline}}

\newcommand{\cprojnh}{\underline{\proj-No-Human}\xspace}
\newcommand{\cproj}{\underline{\proj}\xspace}
\newcommand{\cagent}{\underline{\textsc{Blackbox-Agent}}\xspace}
\newcommand{\cllamea}{\underline{\textsc{LLaMEA-HPO}}\xspace}

\newcommand{\Sect}[1]{Sec.~\ref{#1}}
\newcommand{\Fig}[1]{Fig.~\ref{#1}}
\newcommand{\Tbl}[1]{Tbl.~\ref{#1}}
\newcommand{\Lst}[1]{Lst.~\ref{#1}}
\newcommand{\Eqn}[1]{Eqn.~\ref{#1}}
\newcommand{\Apx}[1]{Apdx.~\ref{#1}}
\newcommand{\Alg}[1]{Algo.~\ref{#1}}

\newcommand{\specialcell}[2][c]{\begin{tabular}[#1]{@{}c@{}}#2\end{tabular}}
\newcommand{\note}[1]{\textcolor{red}{#1}}

\def\cG{{\mathcal{G}}}
\def\cC{{\mathcal{C}}}
\def\cF{{\mathcal{F}}}
\def\cM{{\mathcal{M}}}
\def\cS{{\mathcal{S}}}
\def\cR{{\mathcal{R}}}
\def\cRC{{\mathcal{RC}}}
\newcommand{\mode}[1]{\underline{\textsc{#1}}\xspace}

\newcommand{\para}[1]{\textbf{#1}~~}

\newcommand{\no}[1]{#1}
\renewcommand{\no}[1]{#1}
\newcommand{\RNum}[1]{\uppercase\expandafter{\romannumeral #1\relax}}

\newcommand{\PBox}[1]{\vspace*{.05cm}\noindent\fbox{\parbox{.98\columnwidth}{\vspace*{.05cm}{#1}}}\vspace*{.05cm}}

\newcommand{\revise}[1]{\textcolor{blue}{#1}}
\begin{abstract}
  Graphics rendering is computationally expensive, particularly on resource-constrained devices.
Exploiting human visual perception can reduce rendering cost with minimal perceptual quality loss.
However, discovering effective optimizations requires navigating a vast design space of rendering algorithms, program structures, and tunable parameters, making manual exploration impractical.

We present \proj, a human-in-the-loop code search system that discovers graphics programs along the latency–quality Pareto frontier.
\proj introduces three key techniques.
First, it decouples code search into an LLM-driven search for novel program \textit{structures} and a search for program \textit{parameters}.
Second, it efficiently explores the joint structure–parameter space under a limited compute budget.
It achieves this by exploiting observations across programs to prioritize sampling regions of the search space with the greatest expected improvement to the Pareto frontier.
Third, it learns application-specific perceptual quality metrics from limited human feedback, enabling optimization that better aligns with human perception.
Subjective user studies show that programs generated by \proj are preferred by participants, at statistically significant margins, over those generated by a black-box coding agent and by LLM-based evolutionary search.

\end{abstract}



\maketitle

\section{Introduction}
\label{sec:intro}

Graphics rendering programs are ubiquitous across applications, from video games and film to virtual and augmented reality~\cite{akeninemoller2018realtime,pharr2023physically}.
The preeminent challenge of graphics rendering is its computational cost, epitomized by highly computationally expensive algorithms such as ray tracing~\cite{whitted1980improved,kajiya1986rendering,bitterli2020spatiotemporal,schied2017spatiotemporal} and neural rendering~\cite{mildenhall2020nerf,kerbl2023gaussian,tewari2022advances}.
At the same time, hardware is always constrained, especially in emerging modalities such as AR and VR, which are heavily constrained in terms of available compute, power, and battery~\cite{leng2019energy,duinkharjav2022color,ujjainkar2024exploiting}.

One critical direction for optimizing the system cost of graphics rendering programs is to lower the quality of the rendered stimuli in the least perceptually objectionable way.
This is possible because the human visual system is lossy, and not all distortions are equally perceptible.
Numerous visual perceptual phenomena have been exploited to optimize graphics programs~\cite{guenter2012foveated,patney2016towards,stengel2016adaptive,kaplanyan2019deepfovea,tursun2019luminance,walton2021beyond,denes2020perceptual,duinkharjav2022color,ujjainkar2024exploiting}, from ventral metamerism~\cite{freeman2011metamers} and contrast sensitivity~\cite{barten1999contrast,ashraf2024castlecsf} to chromatic adaptation~\cite{fairchild2013color, chen2025modeling} and foveation~\cite{rosenholtz2016capabilities}.

Optimized renderings thus lie in a latency-vs-visual-quality trade-off space.
However, identifying the Pareto-optimal frontier in this trade-off space is challenging.
Numerous optimizations with different quality levels are possible because we can combine a wide array of perceptual and code optimization techniques.

Consider rendering a Godot---a popular game engine---scene on a Quest Pro VR headset.
Just three out of dozens of optimizations found in our experiments are: lower-precision shadow maps, rendering colors coarsely in the periphery (foveated shading), and rendering at a lower resolution and then upscaling.
Each strategy requires code and algorithmic modifications.
They also come with numerous tunable knobs, such as storage precision, distance to start foveation, and downscale percentage.
Every concrete implementation lies somewhere in a trade-off space that is too large for engineers to explore manually.

LLM-based coding agents promise to automate this exploration~\cite{qu2026coral}.
Yet using coding agents as a black box to drive graphics code synthesis is inefficient: not only do they incur high token/monetary costs and require significant compute resources/time to benchmark the proposed programs, but they also fail to numerically explore the parameter space~\cite{ferreira2026can,pelleriti2026what,huang2024exploring}.
Our solution is \proj, a human-in-the-loop code search system for graphics code.
Given a seed program and a set of input scenes, \proj outputs a collection of programs on the latency-quality Pareto frontier.
\proj has three main ingredients.

\para{Decoupling program structures from program parameters.}
\proj must effectively navigate the vast design space of graphics programs.
The challenge is not only to optimize an existing program's parameters, but to discover entirely new program structures.
Recent works on LLM-driven code search and optimization~\cite{romeraparedes2024mathematical,novikov2025alphaevolve,lange2026shinkaevolve} show that LLMs can propose qualitatively different program structures at the cost of efficiency, as each LLM invocation is expensive.

Our key insight is to decouple program optimization into two levels: (1) an LLM-driven structural search over hyperprograms, each defined by a set of tunable parameters, and (2) a parameter search that explores the parameter spaces of these hyperprograms to instantiate concrete programs.

\para{Effective exploration of the joint structure–parameter space.}
A naive approach to exploring the joint structure–parameter space would be to exhaustively search the parameter space of every hyperprogram the LLM proposes.
However, this approach is inefficient for two reasons.
First, many hyperprograms, or regions of their parameter spaces, yield concrete programs that cannot improve the current latency–quality Pareto frontier.
Allocating equal computational resources across the entire search space would, therefore, waste evaluations on unpromising candidates.
Second, and perhaps more surprisingly, parameter evaluations of one hyperprogram may provide valuable information for exploring the parameter spaces of \textit{other} hyperprograms.
Treating each hyperprogram independently does not exploit such shared information.

To address these challenges, we develop an adaptive sampling algorithm that prioritizes concrete programs with the greatest potential to advance the Pareto frontier.
Specifically, our algorithm (1) models uncertainty across the joint structure–parameter space using observations from prior evaluations, enabling knowledge transfer across hyperprograms, and (2) leverages this uncertainty to select new evaluations that maximize the \textit{expected expansion} of the Pareto frontier through Bayesian optimization.

\para{Human-in-the-loop perceptual quality metric.}
Finally, constructing a meaningful latency--quality Pareto frontier requires a reliable measure of visual quality.
Existing image-quality metrics are inadequate for two reasons.
First, they often correlate poorly with human perception.
Second, recent work suggests that perceptual quality is inherently application-dependent, as different rendering applications produce distinct types of visual artifacts~\cite{mustafa2022training,hanji2022comparison}.
Consequently, a general-purpose quality metric may fail to capture the perceptual tradeoffs relevant to a particular application.

We address these challenges by proposing a human-in-the-loop methodology to learn application-specific perceptual quality metrics, which correlate well with subjective human preference and can directly guide program optimization.
However, human evaluation is expensive and inherently difficult to scale.
We develop a strategy that integrates sparse human feedback to learn an application-specific perceptual metric.
This enables us to extract informative perceptual observations from a limited human-evaluation budget.

In short, our contributions are as follows:

\begin{enumerate}
    \item We develop \proj, a code search system for generating computer graphics programs on the latency-vs-quality Pareto frontier.
    \item We propose a Bayesian optimization framework that accounts for uncertainty in unexplored regions of the search space to generate Pareto-optimal programs efficiently.
    \item We propose a methodology that integrates sparse human feedback to form application-specific quality metrics for graphics code.
    \item Through subjective user studies, we demonstrate that programs generated by \proj are preferred by participants, at statistically significant margins, over those generated by a black-box coding agent (Opus 5.5, high reasoning) and an LLM-based evolutionary search framework~\cite{vanstein2025inloop}.
\end{enumerate}

\section{Related Work}
\label{sec:related}

\subsection{Code Search}
\label{sec:related_ga}

Code search for computer graphics has long been studied under the name of shader simplification.
Earlier techniques often used evolutionary frameworks~\cite{sims1991artificial,brady2014genbrdf,sitthiamorn2011genetic} with mutations limited to local edits in the abstract syntax tree (AST).
While they can modify program structure by rewriting the AST, they cannot modify higher-level aspects of the algorithm, the sampling strategy, or introduce new parameters, which motivates LLM-driven code search for graphics and imaging~\cite{yuksel2025aicoartist,hu2025llm,yin2026autonomous}.

LLM-driven code search broadly falls into evolutionary searches and general-purpose coding agents.
Evolutionary strategies such as ELM~\cite{lehman2023evolution}, FunSearch~\cite{romeraparedes2024mathematical}, AlphaEvolve~\cite{novikov2025alphaevolve}, and OpenEvolve~\cite{sharma2025openevolve} use LLMs as stateless mutators that modify a parent program to produce a child program.
More recent work suggests that coding agents may now outperform evolutionary strategies and other handcrafted code search frameworks, as models improve~\cite{qu2026coral}.

Like \proj, several LLM-driven search systems separate the hyperprogram search from the parameter search~\cite{vanstein2025inloop,shojaee2025llmsr,li2026madevolve}.
An important contribution of \proj over them is that we use previously explored hyperprograms and programs to help sample new hyperprograms (\Sect{sec:design:hps}) and programs (\Sect{sec:design:cps}), which we show beats treating each hyperprogram in isolation.

There also exists a vast literature of auto-tuning, such as OpenTuner~\cite{ansel2014opentuner}, Ansor~\cite{zheng2020ansor}, and MetaSchedule~\cite{shao2022tensor}.
Auto-tuning primarily searches a predefined parameter space for a particular hyperprogram~\cite{ansel2014opentuner}.
\proj searches both the parameter space of a hyperprogram and hyperprograms themselves.

Finally, because \proj intentionally relaxes numerical accuracy during code search, it is a form of approximate code generation.
Most prior work in this domain, such as Green~\cite{baek2010green}, Chisel~\cite{misailovic2014chisel}, STOKE~\cite{schkufza2013stochastic}, Herbie~\cite{panchekha2015automatically}, and equality saturation~\cite{willsey2021egg}, focus on numerical correctness, whereas \proj deals with perceptual correctness of human-facing graphics renders.

\subsection{Bayesian Optimization}
\label{sec:related_bo}

\proj uses Bayesian optimization (BO) for parameter-space search (\Sect{sec:design:cps}).
BO is a standard approach to tuning (hyper-)parameters when evaluation trials are expensive, and is available in widely used tools such as SMAC~\cite{hutter2011smac}, Optuna~\cite{akiba2019optuna}, and BoTorch~\cite{balandat2020botorch}.
BO methods fit a probabilistic proxy---such as a Gaussian process or a Bayesian neural network---to observations to update the posterior.
The proxy model then efficiently selects evaluation trials~\cite{jones1998efficient,snoek2012practical,shahriari2016taking}.

\proj deals with multi-objective BO, searching for a Pareto frontier rather than a single optimum.
The core design decision is how to combine multiple objectives into one.
One approach is to weighted-sum different objectives~\cite{knowles2006parego}.
Our choice for \proj is expected hypervolume improvement (EHVI)~\cite{emmerich2006single}: the expansion of the Pareto frontier introduced by the addition of new programs~\cite{beume2007sms}.
Our approach accounts for uncertainty when predicting performance in unexplored regions of the search space.

\subsection{Perceptual Quality Metrics}
\label{sec:related_metrics}

During code search, \proj must rate the perceptual quality of a generated program in real time using a perceptual quality metric.
Numerous metrics have been proposed to capture different aspects of human vision.
FovVideoVDP accounts for eccentricity~\citep{mantiuk2021fovvideovdp}, ColorVideoVDP models temporal color vision~\citep{mantiuk2024colorvideovdp}, S-CIELAB accounts for spatial patterns~\citep{zhang1997scielab}. Structural and learned metrics capture image structure and semantics~\citep{wang2004image,zhang2018unreasonable,chen2024topiq}.
However, their accuracy can vary across rendering applications and artifact types.
Prior work has explored adapting perceptual models to human judgments~\cite{laparra2017perceptually,wolski2018dataset,zhang2018unreasonable,winata2025metametrics}.
Inspired by these approaches, \proj learns an application-specific perceptual metric from sparse human feedback.
Unlike methods that treat perceptual metric construction as a standalone task, \proj integrates the learned metric into code search.

\section{\proj Overview}
\label{sec:overview}

\begin{figure}[t]
    \includegraphics[width=\linewidth]{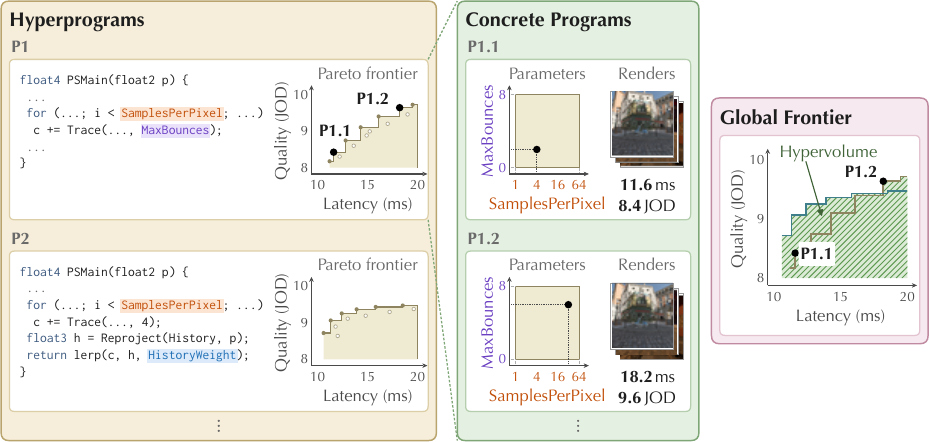}
    \caption{Examples of hyperprograms, concrete programs, Pareto optimal frontiers, and hypervolumes.
    Left: each hyperprogram is a code change to the seed program that declares tunable parameters and their search ranges.
    Middle: a concrete program fixes a value for every parameter of one hyperprogram, becoming a point in the latency-vs-quality space.
    Right: the union of all concrete programs across all hyperprograms gives the global Pareto-optimal frontier, whose area is defined as the hypervolume\protect\footnotemark of the frontier.
    Visual quality is quantified using Just Objectionable Difference (JOD) units; see \Sect{sec:design:metric}.}
    \label{fig:param_programs}
\end{figure}
\footnotetext{The term \textit{hypervolume} originates from multiobjective optimization, where the trade-off space may have arbitrarily many dimensions. In our 2D latency–quality space, hypervolume corresponds to the area under the Pareto frontier.}

We first formally define the problem \proj solves (\Sect{sec:overview:problem}), then provide an overview of how \proj approaches it (\Sect{sec:overview:ideas}).

\subsection{Problem Setup}
\label{sec:overview:problem}

The goal of \proj is to identify a set of Pareto-optimal programs in the quality-vs-latency space, starting from the \textit{seed program}, the unmodified application.
This requires searching a large program design space.
Fundamentally, programs differ in two ways.
First, they could have fundamentally different structures.
For instance, an image denoising program can use a spatial filtering algorithm or a neural network, each of which requires a different program structure.
There are also multiple ways to implement the same algorithm. For example, spatial filtering can be implemented in either image space or frequency space.
We refer to programs that differ in fundamental structures as \textit{hyperprograms}.

Second, a hyperprogram can have multiple knobs to tune.
A ray tracer, for example, lets you choose the number of samples per pixel and the maximum bounce depth;
raster-based pipelines offer knobs like shadow map resolution, anti-aliasing level, anisotropic filtering, and level of detail.
A \textit{concrete program} is thus a hyperprogram $\mathcal{P}$ combined with a set of parameters $\lambda$ specific to $\mathcal{P}$.
We denote a concrete program by $\mathcal{P}(\lambda)$, $\lambda \in \Lambda_\mathcal{P}$, where $\Lambda_\mathcal{P}$ represents all the possible parameter configurations of $\mathcal{P}$.
\Fig{fig:param_programs} illustrates two hyperprograms and two concrete programs of the first hyperprogram.
Benchmarking a concrete program on a target device is referred to as a \textit{trial} in this paper;
a trial yields the program's latency, its mean frame time in milliseconds, and its subjective visual quality, how close its renders look to the seed program's rendering;
both are means over the benchmark's scenes.

Each hyperprogram defines its own Pareto frontier over its concrete programs.
The global Pareto frontier is obtained by considering the union of all concrete programs across all hyperprograms.
The theoretically optimal global front is generally unknowable as it requires benchmarking an infinite number of concrete programs and hyperprograms.
The goal of \proj is to efficiently discover an approximation of this global front.

\subsection{Design Overview}
\label{sec:overview:ideas}

We can only approximate the Pareto front by sampling the program design space.
Because program design is not differentiable, we need gradient-free methods.
One such method uses LLM-driven coding agents, which have been shown to write high-quality programs, outperforming evolutionary frameworks~\cite{qu2026coral,ishibashi2026effective} and other hand-crafted pipelines~\cite{patel2026model}.

However, relying on an LLM as a black box to derive the Pareto-optimal frontier is ineffective for two main reasons.
First, deriving a frontier requires exploring many programs, but each LLM invocation is costly in token/monetary usage and computation time.
Second, while LLMs are seemingly good at proposing new program structures (i.e., hyperprograms), they are less effective as a numerical auto-tuner, i.e., exploring the concrete programs of a given hyperprogram~\cite{ferreira2026can,pelleriti2026what}.

\begin{figure}[t]
    \includegraphics[width=\linewidth]{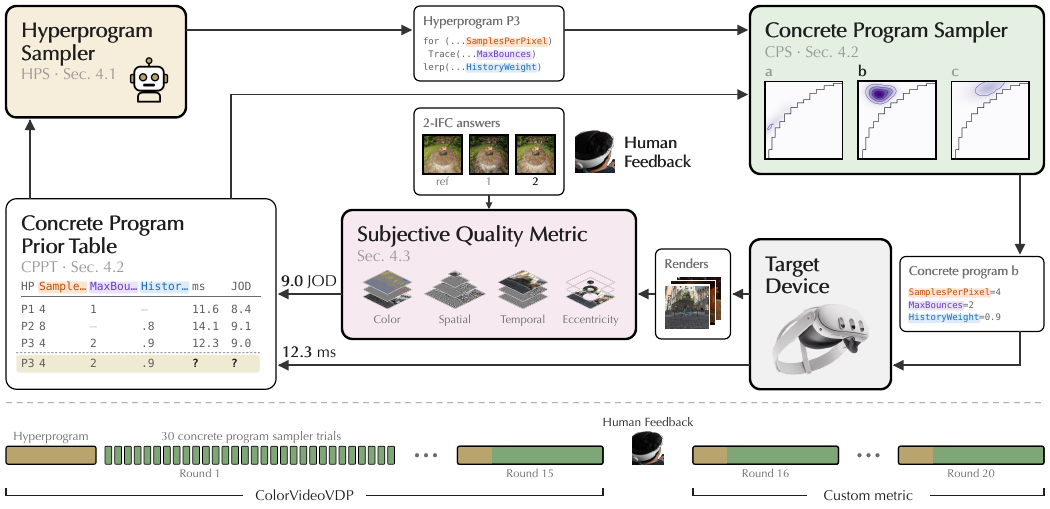}
    \caption{The \proj pipeline. The components and dataflow are shown at the top; a timeline of events is shown at the bottom.
    \proj works in rounds.
    In each round, the HPS writes one hyperprogram with declared parameters and requests the CPS to propose 30 concrete programs.
    Each proposed concrete program is executed on a target device.
    The concrete program prior table (CPPT) stores the latency and quality measurement of all previously explored programs.
    The information in CPPT is used by the CPS to strategically sample the vast search space and propose the next concrete programs to evaluate.
    In the first 15 rounds, the visual quality is measured through ColorVideoVDP~\cite{mantiuk2024colorvideovdp}, a commonly used quality metric;
    after 15 rounds, we integrate subjective human preferences to fit a new quality metric for each application.
    }
    \label{fig:pipeline}
\end{figure}

Our key idea is to decouple the hyperprogram search, which searches for different program structures, from the concrete program search, which searches for parameters under a particular hyperprogram.
We use an LLM to propose qualitatively different hyperprograms, which is invoked less frequently.
This is the hyperprogram sampler (HPS) in \Fig{fig:pipeline} and is discussed in \Sect{sec:design:hps}.

Each hyperprogram produced by the HPS may have a different parameter space, as different hyperprograms may employ distinct algorithms with different sets of tunable parameters.
The concrete program sampler (CPS) must explore the joint search space spanning all hyperprograms proposed by the HPS thus far.

A key novelty of \proj lies in the CPS design, which must efficiently navigate the vast search space when only a limited number of observations can be made;
we describe the CPS in \Sect{sec:design:cps}.
Our key insight is to quantify the \textit{uncertainty} associated with unexplored regions of the search space and use it to guide subsequent evaluations.
Specifically, we formulate concrete program sampling as an optimization problem that maximizes the \textit{expected expansion} of the Pareto frontier.
This way, the CPS prioritizes sampling and evaluating programs with the greatest potential to advance the frontier.

Each concrete program is evaluated along two dimensions: rendering latency and visual quality.
Rendering latency is measured by executing the program on the target platform, such as a desktop GPU or a VR headset.
Visual quality is assessed using a quality predictor that, critically, must align with human perception.
To that end, another key novelty of \proj is a human-in-the-loop methodology for constructing a perceptually meaningful quality predictor that closely correlates with human preferences, as detailed in \Sect{sec:design:metric}.

\section{\proj Design}
\label{sec:design}

This section describes the three main components of \proj in detail: the LLM-driven hyperprogram sampler (\Sect{sec:design:hps}), the uncertainty-aware concrete program sampler (\Sect{sec:design:cps}), and the human-in-the-loop design of the subjective quality metric (\Sect{sec:design:metric}).

\subsection{LLM-Driven Hyperprogram Sampler}
\label{sec:design:hps}

LLMs have demonstrated capability to restructure code and introduce novel approximation techniques absent from the source program~\cite{novikov2025alphaevolve,lange2026shinkaevolve}.
In our experiments, LLMs dramatically redesigned graphics rendering programs (\Apx{sec:eval_optimizations}).
For example, an LLM optimized a baseline Quake~2 RTX path tracer by subsampling the second bounce, then utilized an existing temporal denoiser to average the missing visual information.
We leverage LLMs’ ability to propose such novel program structures to implement the HPS.

The HPS outputs hyperprograms, which are structurally different code implementations, each declaring a set of tuneable parameters with types and search ranges (\Sect{sec:impl:hps}).
A good hyperprogram must contribute novel search-space areas to the existing set of hyperprograms.
Ideally, a hyperprogram should explore a region of quality-latency optimization space that no existing prior hyperprogram covers, while minimizing the area of its introduced parameter space comprised of concrete programs that existing hyperprograms already dominate.

We adopt an out-of-the-box coding agent—Claude Opus 5.5 with High reasoning—as the hyperprogram sampler, prompted with the prompt templates in \Apx{apx:prompts}.
Importantly, the agent operates within a single, persistent session throughout the exploration of a seed program.
This lets the agent leverage insights from earlier explorations of hyperprograms and concrete programs to guide the generation of new, promising hyperprograms.

Intuitively, different hyperprograms often share semantically equivalent parameters or computational components, whose effects on rendering performance may exhibit similar patterns across program structures.
For example, increasing the sampling resolution may have a similar effect on latency across different rendering algorithms.
Such shared behavior enables knowledge transfer across hyperprograms, potentially improving prediction accuracy with fewer evaluations.
Prior work has explored similar opportunities for cross-configuration knowledge transfer~\cite{golovin2017google,wang2023code,jamshidi2017transfer}.

To let observations from previous hyperprograms guide exploration of new hyperprograms, we must connect parameters across hyperprograms that share the same semantic meaning.
To that end, we instruct the agent to reuse a parameter’s name whenever it denotes the same quantity later.
The prompt thus includes instructions to reuse an old parameter’s identifier for semantically identical parameters defined in future hyperprograms.
We repeat this reminder to the agent every time the CPS finishes a round of trials.

In modern deep learning parlance, this design allows the HPS model to perform in-context learning.
LLM-driven evolutionary code search instead restricts each agent's context to only a select few fit parents. It significantly underperforms \proj (\Sect{sec:eval:hv} and \Sect{sec:eval:subj}).

\subsection{Uncertainty-Aware Concrete Program Sampler}
\label{sec:design:cps}

The CPS must strategically select which concrete programs to evaluate next, because the search space defined by the coalition of all hyperprograms’ parameter spaces is vast and evaluating proposed concrete programs is not cheap.
For example, running 3D Gaussian Splatting, an emerging rendering algorithm, takes about 112 seconds on a Quest 3 headset.

A naive approach would be to sample each hyperprogram's parameter space uniformly.
However, this is inefficient because many hyperprograms, or regions of their parameter spaces, yield concrete programs that are unlikely to advance the current frontier.
This suggests that we must 1) predict the latency and quality of programs in the unexplored regions in the space and 2) quantify the likelihood that searching in a region in the search space will advance the frontier.

\begin{figure}[t]
\centering
\begin{subfigure}[b]{0.32\textwidth}
\includegraphics[width=\textwidth]{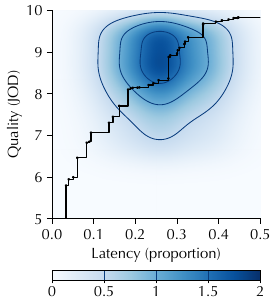}
\caption{Probability density}
\label{fig:ehvi:pdf}
\end{subfigure}
\begin{subfigure}[b]{0.32\textwidth}
\includegraphics[width=\textwidth]{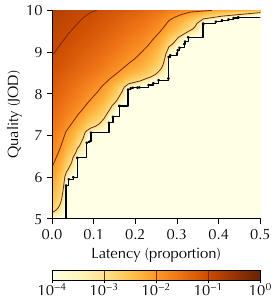}
\caption{Normalized HV improvement}
\label{fig:ehvi:hvi}
\end{subfigure}
\begin{subfigure}[b]{0.32\textwidth}
\includegraphics[width=\textwidth]{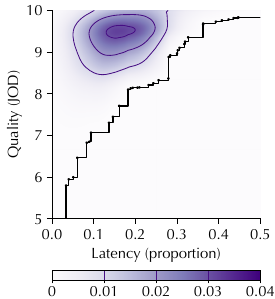}
\caption{Weighted HV improvement}
\label{fig:ehvi:ehvi}
\end{subfigure}
\caption{An example of how Expected Hypervolume Improvement (EHVI) of a program is derived from its performance predictions. \Fig{fig:ehvi:pdf} shows, for a given concrete program, the probability distribution of its latency and visual quality, as predicted by our proxy model. \Fig{fig:ehvi:hvi} shows hypervolume improvement as a function of the current global Pareto frontier for every potential pair of measured quality and latency. \Fig{fig:ehvi:ehvi} plots hypervolume improvement weighted by the likelihood of observing a given latency-quality pair, using the probability distribution in \Fig{fig:ehvi:pdf}. Expected hypervolume improvement is the integration of \Fig{fig:ehvi:ehvi}.}
\label{fig:ehvi}
\end{figure}

To that end, we treat the \textit{predicted} latency and quality of an unexplored concrete program $p$ in the search space as a random variable $Y(p)|\mathcal{T} \in \mathbb{R}^2$, which represents the predicted performance (with two dimensions: latency and quality) of the program $p$ based on the observed performance of all previously evaluated programs $\mathcal{T}$.
For example, \Fig{fig:ehvi:pdf} shows the predicted latency and quality distribution of a program, where the color represents the probability that the program has a particular latency ($x$-axis) and quality ($y$-axis).
Importantly, we treat a program's predicted latency and quality probabilistically to reflect the uncertainty in our predictions given the limited number of programs we have observed so far.
The more programs in $\mathcal{T}$ we have observed, the tighter the distribution $Y(p)|\mathcal{T}$ will be.

Given the predicted distribution of a program, $Y(p)|\mathcal{T}$, we can calculate how the program would expand the Pareto frontier \textit{in expectation}, i.e., the expected hypervolume improvement (EHVI)~\cite{emmerich2006single}, which is formulated as follows:

\begin{align}
\text{EHVI}(p) =  \mathbb{E}_{Y(p)|\mathcal{T}} \left[ \mathrm{HV}\left(U \cup \{p\}\right) - \mathrm{HV}\left(U\right) \right]\label{eq:ehvi}
\end{align}

\noindent where $U$ is the set of programs in the current Pareto frontier, and $\text{HV}(\cdot)$ calculates the hypervolume of the Pareto frontier given programs in $U$.

\Fig{fig:ehvi:hvi} shows how the hypervolume can improve with a new concrete program, whose predicted performance distribution is shown in \Fig{fig:ehvi:pdf}.
Each point in \Fig{fig:ehvi:pdf} is a possible latency-quality pair outcome; the density of the distribution at that point is the proxy model’s belief about the probability of that outcome.
\Fig{fig:ehvi:ehvi} plots the potential hypervolume improvement, weighted by the probability distribution of latency-quality scores for the concrete program.
We therefore derive the expected hypervolume improvement by integrating over this function.

The remainder of this section discusses: 1) how we expand the Pareto frontier given the predicted performance distributions $Y(p)|\mathcal{T}$, and 2) how $Y(p)|\mathcal{T}$ is estimated in the first place.

\para{Expanding the frontier.}
Our goal is to prioritize exploring concrete programs with high EHVI, as these programs have the greatest potential to advance the current Pareto frontier.
In an ideal world, \proj would search over all programs, evaluate their EHVIs, and select the programs with the highest EHVIs.
Doing so is intractable because the search space is impossibly vast.

Instead, we propose an EHVI-guided sampling strategy: we estimate EHVI for a finite sample of candidate concrete programs and choose candidates with the highest EHVIs.
In particular, we sample 1024 candidates per hyperprogram: 256 are Sobol sampled, and 768 are derived from random perturbations of concrete programs along the hyperprogram’s current frontier.
The perturbations concentrate new proposed candidates near the frontier, where improvement is likely.
The CPS then estimates the EHVI of each candidate via Monte Carlo integration~\cite{daulton2020differentiable}, since calculating \Eqn{eq:ehvi} involves integrating over $Y(p)|\mathcal{T}$, which has no analytical form.

We add each evaluated program, along with its parameter configuration and measured latency and visual quality, to the observation set $\mathcal{T}$.
Using a synthetic example, \Fig{fig:shared_table} illustrates the observation set $\mathcal{T}$, which we call the Concrete Program Prior Table (CPPT).
Each entry in the CPPT corresponds to a concrete program and contains the unique ID of the corresponding hyperprogram and the set of tunable parameters.
Some parameters are shared across hyperprograms because they represent the same semantic concepts, even when the underlying program structures differ.
The table’s ``parameter vocabulary’’ is defined as the union of the parameter sets of all hyperprograms; many columns of the parameter vocabulary will be \texttt{NULL}, since some parameters are not shared between hyperprograms.
By aggregating parameters and observed performance across hyperprograms, CPPT lets us leverage observations across different hyperprograms’ concrete programs to model $Y(p)$, which we discuss next.

\para{Performance prediction.}
To evaluate $\mathrm{EHVI}(p)$, we must predict $Y(p)|\mathcal{T}$, the distribution of rendering latency and visual quality for a candidate concrete program $p$.
This presents two key challenges.
First, the mapping from a program’s tunable parameters to its performance is generally non-differentiable, precluding direct gradient-based optimization.
We, therefore, must build proxy models to predict the distributions of latency and visual quality.

Second, evaluating concrete programs is computationally expensive, so these proxy models must be accurate even with limited observations.
Fortunately, even though the number of concrete programs explored in a given hyperprogram might be limited, the total number of concrete programs across all hyperprograms is much larger.
As discussed in the HPS design (\Sect{sec:design:hps}), observations from previously evaluated programs in $\mathcal{T}$ can inform predictions for new programs, even when they belong to different hyperprograms.

Motivated by these considerations, we model $Y(p)|\mathcal{T}$ as a posterior distribution predicted through Bayesian inference.
The prediction is progressively refined as we incorporate the performance of newly evaluated programs into the observation set $\mathcal{T}$.
A conventional choice for Bayesian optimization is Gaussian processes (GPs)~\cite{rasmussen2006gaussian}, which the programming language community has used for compiler autotuning~\cite{hellsten2023baco}.
However, GPs typically rely on manually selected kernel functions to encode prior assumptions about the underlying performance landscape.
When these assumptions poorly capture the complex relationships between program configurations and their performance, GPs may require substantial observations to produce accurate posterior predictions~\cite{shahriari2016taking}.

In \proj, we use TabPFN v2, a recent transformer-based proxy model pretrained on millions of synthetic tabular prediction tasks~\cite{hollmann2025accurate}.
In our setting, TabPFN predicts the rendering latency and visual quality of unevaluated programs from previously evaluated programs.
The pretraining effectively equips TabPFN with priors over a broad class of functions, capturing common statistical patterns such as nonlinear dependencies and interactions among input features.
Since these patterns can also arise in mappings from program parameters to performance, the learned priors can help TabPFN make accurate predictions from limited evaluations.
From a practical perspective, TabPFN also suits our CPPT well, as it naturally handles missing values and categorical features, both of which arise when handling hyperprograms with a variety of overlapping parameters.
Importantly, TabPFN also predicts a probability distribution of values, rather than a point estimate.
Additionally, TabPFN performs best in scenarios with low data volumes (fewer than 10,000 samples), which matches the number of concrete program samples \proj operates on~\cite{hollmann2025accurate}.

\begin{figure}[t]
    \centering
    \begin{tikzpicture}
        \matrix (m) [matrix of nodes, nodes in empty cells, column sep=0pt, row sep=0pt,
            nodes={font=\footnotesize, minimum height=1.5em, inner sep=2pt, anchor=center},
            column 1/.style={nodes={minimum width=6.5em}},
            column 2/.style={nodes={minimum width=5.5em}},
            column 3/.style={nodes={minimum width=5.5em}},
            column 4/.style={nodes={minimum width=5.5em}},
            column 5/.style={nodes={minimum width=3.5em}},
            column 6/.style={nodes={minimum width=6em}},
            column 7/.style={nodes={minimum width=6em}}]
        {
            hyperprogram & \texttt{splat\_frac} & \texttt{sh\_degree} & \texttt{sort\_mode} & scene & |[fill=blue!12]| latency (ms) & |[fill=blue!12]| quality (JOD) \\
            3 & 0.50 & 3 & |[fill=black!12, text=black!55]| \texttt{NULL} & 1 & 412.1 & 8.7 \\
            3 & 0.50 & 3 & |[fill=black!12, text=black!55]| \texttt{NULL} & 6 & 455.0 & 8.4 \\
            5 & 0.35 & |[fill=black!12, text=black!55]| \texttt{NULL} & radix & 1 & 298.6 & 7.9 \\
            7 & 0.80 & 2 & bitonic & 4 & 510.3 & 9.2 \\
            8 & 0.40 & 1 & radix & 6 & |[fill=orange!25]| ? & |[fill=orange!25]| ? \\
        };
        \draw[thick] (m-1-1.north west) -- (m-1-7.north east);
        \draw (m-1-1.south west) -- (m-1-7.south east);
        \draw[dashed] (m-6-1.north west) -- (m-6-7.north east);
        \draw[thick] (m-6-1.south west) -- (m-6-7.south east);
        \draw[decorate, decoration={brace, amplitude=4pt, raise=3pt}] (m-1-2.north west) -- (m-1-4.north east) node[midway, above=8pt, font=\footnotesize] {parameter vocabulary};
        \draw[decorate, decoration={brace, amplitude=4pt, raise=3pt}] (m-1-6.north west) -- (m-1-7.north east) node[midway, above=8pt, font=\footnotesize] {targets};
    \end{tikzpicture}
    \caption{
    An example Concrete Program Prior Table (CPPT) passed to the TabPFN proxy model.
    The hyperprogram ID, scene ID, and a parameter vocabulary across all hyperprograms are passed in as input features, alongside two target features: quality (JOD) and latency (ms).
    If a hyperprogram does not use a parameter, its corresponding value is set to NULL.
    Parameters can be integers, floats and categorical.
    The scene and hyperprogram features are categorical, despite being rendered as integers on this table.
    The first four rows, the training data, have nonempty target cells.
    The model's job is to fill in the target cells of the test data, in the last row.
    }
    \label{fig:shared_table}
\end{figure}

\subsection{Human-in-the-Loop Design of Subjective Perceptual Quality Metric}
\label{sec:design:metric}

During CPS, \proj must, in real time, measure the latency and perceptual quality of (the rendering output of) a generated program.
While latency is easily measured on the target device,
human visual quality is more difficult to measure.
Ideally, a set of human observers could judge every single render generated by \proj, but that quickly becomes unscalable.
We therefore rely on visual quality metrics as a proxy for perceptual quality.

However, the graphics community widely knows that no single metric correlates well with subjective human preference~\cite{cadik2012new,mustafa2022training}.
Metrics such as PSNR and SSIM~\cite{wang2004image,huynhthu2008scope} are designed to reflect numerical, rather than subjective perceptual, errors over the ground-truth images.
Other metrics such as LPIPS and ColorVideoVDP~\cite{zhang2018unreasonable,mantiuk2024colorvideovdp} are calibrated on datasets with varying reference image types and distortion types;
therefore, their predictions can be systematically inaccurate for certain types of image quality degradation present in our optimization targets~\cite{hanji2022comparison}.

To address these concerns, \proj customizes a visual quality metric for each application, informed by a small batch of subjective human feedback.
In the remainder of this section, we describe: 1) the protocol through which the subjective human feedback is collected, 2) how our quality metric is defined and parameterized, and 3) how the metric is fit using human data.

\begin{figure}[t]
\includegraphics[width=\textwidth]{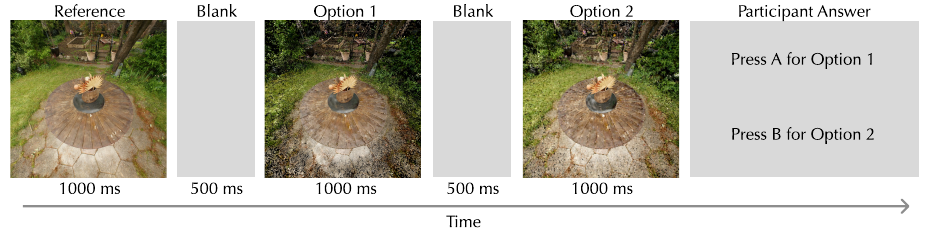}
\caption{A visual demonstration of a two-interval forced-choice (2-IFC) comparison. Participants are presented with one reference render followed by two option renders. Each render is displayed for 1 second and is separated by a 500-millisecond grey screen. After viewing all three options, the observer is instructed to indicate which option, A or B, is a more faithful rendering of the reference.}
\label{fig:2ifc}
\end{figure}

\para{Two-interval forced choice.}
Observers make each comparison in a two-interval forced choice (2-IFC) task (visually demonstrated in \Fig{fig:2ifc}).
2-IFC tasks are well-established for visual quality assessment~\cite{chen_pea-pods_2024, metasapiens}.
\Fig{fig:2ifc} shows a visual representation of a 2-IFC task.
The reference (original) render and the two option renders appear sequentially on the display, separated by a blank screen.
The observer is instructed to indicate which option is closer to the reference.
The choice is forced, as the observers must pick one of the two provided options.
If two options are of equal perceptual degradation, observers pick either option about half of the time in expectation.
However, differences in visual quality will tilt this ratio away from chance level.
Larger differences in visual quality thus correspond to more lopsided choice rates.

\para{Quality metric.}
Human visual quality judgments, such as those collected through the 2-IFC task above, are inherently noisy both within a participant and across participants~\cite{zhao2026multidimensional}.
Therefore, we model the visual quality of an image as a distribution rather than a single scalar value.
Most visual quality metrics, including SSIM~\cite{wang2004image}, LPIPS~\cite{zhang2018unreasonable}, and FLIP~\cite{andersson2020flip}, output a single scalar per image, so they cannot capture intra- and inter-observer variation.

Instead, \proj models the subjective quality of an image $i$ using a Gaussian distribution with probability density function $G(x_i;\mu_i,\sigma)$.
Each image has its own mean $\mu_i$, while all images share a common standard deviation $\sigma$.
We calibrate $\sigma$ so that a difference of one between the mean parameters of two images corresponds to a 75\% probability of selecting the higher-quality image in a forced-choice comparison.
The mean of an image’s distribution is called the image's Just Objectionable Difference (JOD) score~\cite{perezortiz2020pairwise}.
By convention, the reference rendering is assigned a score of 10 JODs.
More formally, image JOD scores are related to the human feedback as follows:
\begin{equation}
\Pr \left[ A \succ B \right] = \Phi \left( \Phi^{-1}\left(0.75\right) \cdot \left(Q \left(A \right) - Q \left(B \right) \right) \right),
\label{eq:jod}
\end{equation}

\noindent where $\Pr \left[ A \succ B \right]$ is the likelihood of a participant preferring image $A$ over image $B$.
$Q\left( A \right)$ and $Q\left( B \right)$ represent the JOD scores of $A$ and $B$, respectively.
$\Phi$ represents the Cumulative Distribution Function (CDF) of the normal distribution.
$\Phi^{-1}$ is the inverse CDF.
The constant $\Phi^{-1}\left(0.75\right)$ maps a difference of 1 JOD to a 75\% preference rate.

\para{Regressing the metric.}
While deep neural networks commonly predict image quality~\cite{zhang2018unreasonable,chen2024topiq}, they typically require large amounts of training data.
Collecting such data is impractical, as human perceptual studies are expensive and yield only sparse feedback through two-interval forced-choice (2-IFC) tasks.
Instead, \proj introduces a parameter-efficient JOD predictor grounded in first principles of human vision.

We first decompose each input image along four perceptual dimensions: color $c$, spatial frequency $s$, temporal frequency $t$, and retinal eccentricity $e$~\cite{ashraf2024castlecsf}.
We then compute the local contrast at each pixel $p$ for each combination $b=(c,s,t,e)$, which we call a \textit{perceptual bin}.
The resulting representation, known as a \textit{contrast pyramid}, approximates how the human visual system encodes visual information~\cite{peli,mantiuk2024colorvideovdp,ashraf2024castlecsf}.
By organizing visual information into a small number of perceptually meaningful dimensions, the contrast pyramid provides a compact representation that enables parameter-efficient quality prediction.

Seminal psychophysical studies have established that human visual sensitivity varies across perceptual bins.
For instance, sensitivity to chromatic contrast falls off at lower spatial frequencies than sensitivity to luminance contrast~\cite{mullen1985contrast}, and sensitivity to high-frequency contrast drops with eccentricity~\cite{pointer1989contrast,ashraf2024castlecsf}.
Our metric accounts for these phenomena by weighting the contrast error at each perceptual bin differently:

\begin{align}
Q(A) = f(C_A(p, b) - C_{\mathrm{ref}}(p, b); \theta),
\end{align}

\noindent where $C_A(p,b)$ denotes the contrast at pixel $p$ and perceptual bin $b$ in a rendered image $A$, while $C_{\mathrm{ref}}(p,b)$ denotes the corresponding contrast in the ground-truth reference image.
Their difference represents the contrast error.
The vector $\theta \in \mathbb{R}^{11}$ contains the tunable weights, and $f(\cdot)$ specifies how these weights are applied to the contrast errors.
We fit the weights to observers’ pairwise preferences using maximum likelihood estimation (MLE)~\cite{perezortiz2017practical}.
We provide further mathematical details
in \Sect{sec:impl:metric}.

\section{Implementation Details}
\label{sec:details}

We describe key implementation details of the HPS (\Sect{sec:impl:hps}), the CPS (\Sect{sec:impl:cps}), and the quality metric (\Sect{sec:impl:metric}).

\subsection{Hyperprogram Sampler}
\label{sec:impl:hps}

\proj implements the HPS as a single coding agent session (Claude Opus 5.5, high reasoning) whose lifespan lasts the entire run.
The agent works in rounds.
Each round, the agent produces one new hyperprogram.
In the first round, the agent receives a prompt with instructions about the optimization problem, the evaluation criteria, and how to use the tools.
Between rounds, the CPS evaluates a set of new concrete programs.
After the CPS finishes, the HPS agent receives all new data from the CPS benchmarking sessions.

\para{Task definition.}
The first-round prompt tells the agent what to optimize, which files it may modify, and how its work is scored.
We explicitly inform the agent that the goal is to maximize the hypervolume of concrete programs benchmarked across all hyperprograms.
We describe how quality is scored, the files the agent may edit, and general rules of thumb that define what types of optimizations are valid and which are invalid.
We also provide the agent with instructions on how to define the parameter search space associated with each hyperprogram, as well as the instructions for how to use the tools we define and how to submit a hyperprogram for evaluation.
Abridged versions of the prompts are in \Apx{apx:prompts}.

\para{Defining the parameter search space.}
When proposing a new hyperprogram, an HPS agent must not only implement the code but also define the parameter search space associated with the hyperprogram.
The HPS agent writes a JSON file declaring each tunable parameter's name, type (integer, float, or categorical), range, and default value.
One such example is provided below:
\begin{verbatim}
{"name": "hp_tile_size", "type": "int", "low": 4, "high": 16,
 "step": 4, "default": 8, "files": ["src/shaders/my_pass.comp"]}
\end{verbatim}

Parameters with the same meaning shared across hyperprograms are instructed to use the same variable name to facilitate information transfer between hyperprograms via the CPS (\Sect{sec:design:hps}).
Additionally, if the agent settles on a constant value for a parameter for future hyperprograms, it may still communicate the set parameter value to the CPS.
For example, if the LLM decides that an \texttt{hp\_tile\_size} of 8 is optimal, and that this parameter need not be explored in the future, it can use the following declaration for future hyperprograms.
\begin{verbatim}
{"name": "hp_tile_size", "type": "fixed", "value": 8}
\end{verbatim}

When the HPS agent submits a hyperprogram, the system checks the JSON parameter definition file for syntactic correctness.
The system rejects an invalid JSON file and provides feedback on where and how it is malformed.
The agent may also modify the parameter search spaces of previously submitted hyperprograms.
However, it may only modify the search ranges of the defined parameters.
Changing a parameter's type or adding parameters to an old hyperprogram is rejected.

\para{CPS feedback.}
After a CPS round concludes, \proj relays the benchmarked latency and quality information back to the HPS agent.
We provide the agent with tables mapping the hyperprogram and parameter combinations tested to the benchmarked latency and quality scores.
We also provide the agents with the rendered artifacts.
The resume prompt points the HPS agent to these resources, and reminds the agent to keep parameter names describing the same quantities constant across hyperprogram definitions.

\para{Sandboxing.}
To benchmark \proj's efficacy cleanly and prevent benchmark hacking, we impose several sandboxing measures on the agent.
Namely, we forbid \proj agents from accessing network resources and prevent agents from contacting other Claude sessions.
\proj rejects any changes to files outside of the defined optimization surface and also limits access to files outside of the isolated directory.

\subsection{Concrete Program Sampler}
\label{sec:impl:cps}

The CPS's goal is to sample concrete programs that maximize EHVI (\Eqn{eq:ehvi}) and actually evaluate their latency and quality on target devices.

\para{Predicting quality and latency.}
We apply TabPFN v2~\cite{hollmann2025accurate}, which predicts the latency distribution and quality distribution of a given concrete program and a given input scene.
The quality and latency of a concrete program are its means over all $K$ scenes.

TabPFN cannot make accurate predictions without prior data.
Each time the HPS submits a new hyperprogram for evaluation, we let the agent propose 5 concrete programs and Sobol sample another 5 concrete programs.
These 10 programs are evaluated and added to the CPPT to bootstrap the CPS prediction, which evaluates another 20 concrete programs, as described in \Sect{sec:design:cps}.

\para{Accelerating evaluation of sampled programs.}
Evaluating concrete programs is time-consuming, particularly when the CPS must explore hundreds of candidates on mobile GPUs (e.g., on VR headsets).
For example, evaluating a single concrete program for Godot 4.8's Mobile renderer~\cite{godotengine_godot_2026} takes 198 seconds on a Meta Quest Pro headset.
Note that while the actual per-frame latency is insignificant, latency measurements are repeated to ensure that measurement noise is minimal.
Additional time is spent extracting rendered scenes from the headset, and analyzing the results using a visual quality metric.

To accelerate evaluation, we parallelize benchmarking across 4 VR headsets.
To ensure consistent and comparable latency measurements across devices and benchmark runs, \proj fixes the GPU clock frequency on each target device.
We select a sufficiently low frequency to prevent thermal throttling, minimizing latency variability caused by fluctuations in GPU clock speed.

Another strategy for accelerating concrete program evaluation is scene subsampling.
A concrete program's latency is its average latency across all input scenes (e.g., different input meshes).
Consequently, the computational cost of evaluation scales linearly with the number of scenes.
To reduce this computational cost, we evaluate each concrete program on only a subset of scenes, exploiting correlations in how different programs perform on the same scenes.
This follows the same principle underlying cross-program knowledge sharing in our CPPT-based performance prediction (\Sect{sec:design:cps}).
Specifically, for each concrete program, we randomly select two scenes for actual evaluation and use TabPFN to predict latency and visual quality on the remaining scenes.

\subsection{Quality Metric}
\label{sec:impl:metric}

\para{Perceptual bins.}
We decompose each image into four channels.
The first axis is the color axis, $c$.
The second is spatial frequency, $s$.
We utilize a Laplacian pyramid to decompose each color bin's stimuli further into three distinct bands representing spatial frequency.
Contrast is computed here by dividing each band's value at a pixel by the mean luminance around that pixel.
The third axis is temporal frequency, $t$.
Like the spatial frequency axis, this axis decomposes the stimuli temporally using a one-dimensional Laplacian pyramid tabulated along the temporal axis.
The final axis, retinal eccentricity $e$, groups pixels by where they fall in the viewer's visual field.
Eccentricity is the angle between a pixel and the center of the viewer's gaze.
We group pixels into three rings, $[0, 10)$ degrees, $[10, 22.5)$ degrees, and $[22.5, 90)$ degrees.

A perceptual bin is one combination of the four channels, $b = (c,s,t,e)$.
We use $P_b$ to denote the set of pixels in bin $b$, and $C_A(p,b)$ for the contrast of render $A$ at pixel $p$ of bin $b$.
Our metric then computes the contrast error of each bin with the following equation:

\begin{equation}
    D_b(A) = \frac{1}{|P_b|} \sum_{p \in P_b}
    \frac{\lvert C_A(p,b) - C_{\mathrm{ref}}(p,b) \rvert}{\operatorname{mask}(p,b)},
    \label{eq:bin}
\end{equation}

\noindent where $D_b(A)$ is the contrast error of image $A$ in bin $b$, $\lvert P_b \rvert$ is the number of pixels in the bin, and $C_{\mathrm{ref}}(p,b)$ is the contrast of the reference image.
The numerator is the contrast difference between render $A$ and the reference at pixel $p$ in bin $b$.
The denominator models contrast masking~\cite{dalyvdp}, which predicts the visibility of a contrast error.
Intuitively, contrast discrepancies between the reference and rendered images in noisy, high-contrast regions are much harder to spot than the same discrepancy in a clean section of the image.

In practice, each application we evaluate (see \Sect{sec:eval:exp} and \Tbl{tab:applications}) uses only three of the four dimensions.
We evaluate the two VR applications on still images.
A still image has no temporal content, so two of the three temporal bands are always zero.
The Quake 2 RTX application renders video, but is judged on a monitor, where consistent eye tracking is not possible.
Therefore, we cannot reliably decompose the video content by retinal eccentricity.
In all three applications, our metric has (in practice) 27 bins.

\para{Bin weights.}
Each bin $b$ is assigned a weight $w_b$, which represents how sensitive a viewer is to errors in that bin.
The pyramid metric learns these weights from pairwise comparison data.
To reduce the number of parameters we need to fit (both to reduce the amount of 2-IFC data we must gather, and to prevent overfitting),
we assume that bin weights vary smoothly along every axis, $c$, $s$, $t$, and $e$, and that neighboring bins have similar sensitivities.
This allows us to avoid fitting weights independently.
We model the logarithm of the weights as a smooth surface over the bins.
Instead of fitting each of the 27 weights $w$, we compute the 27 weights from 9 coefficients $\boldsymbol{\beta}$:

\begin{equation}
    \log \mathbf{w} = X \boldsymbol{\beta}.
    \label{eq:weights}
\end{equation}

\Eqn{eq:weights} is a linear model that maps the 9 coefficients to the original 27 weights.
$\mathbf{w}$ is a 27-length vector composed of the bin weights, $\boldsymbol{\beta}$ is the vector of 9 coefficients, and $X$ is a constant $27 \times 9$ matrix.
Each row of $X$ encodes a bin's position along the three axes.
Each column shows how each input parameter $\boldsymbol{\beta}$ affects the respective bin's weight.
Six of the coefficients in $\boldsymbol{\beta}$ define how weights change along each axis ($c$, $s$, $t$, $e$).
The other three coefficients define how each pair of axes interacts (remember that we effectively have 3 axes for the applications we benchmark).
We compute $\log \mathbf{w}$ instead of tabulating $\mathbf{w}$ directly, to ensure $\mathbf{w} > 0$.
Full matrix in \Apx{apx:mat}.

We then weight the bin errors, sum them, and map the sum to a JOD score via a power law, inspired by \citet{mantiuk2024colorvideovdp}.
\begin{equation}
    Q_\theta(A) = 10 - a\,\Big(\sum_{b} w_b\, D_b(A)\Big)^{\gamma},
    \label{eq:pool}
\end{equation}
\noindent where the scale $a > 0$ converts weighted error into JODs, and the exponent $\gamma > 0$ bends the conversion: with $\gamma < 1$ the first errors cost the most, and with $\gamma > 1$ large errors cost disproportionately.
The subscript $\theta$ collects the parameters that the fit chooses: $a$, $\gamma$, and the coefficients that generate the weights.
Together, the metric has 11 parameters ($\theta$ denotes all parameters jointly): 9 weight-deriving parameters $\boldsymbol{\beta}$ and 2 JOD fitting parameters, $a$ and $\gamma$.

\para{Fitting the pyramid.}
The parameters $\theta$ are fit to a dataset of 1000 2-IFC comparisons through maximum likelihood estimation (MLE), as formulated in \Eqn{eq:jod}:
\begin{equation}
    \hat{\theta} = \arg\max_{\theta}\; \sum_{i=1}^{n}
    \log \Pr{}_\theta \left[ A_i \succ B_i \right],
    \label{eq:fit}
\end{equation}

\noindent where comparison $i$ of the batch's $n$ total comparisons records that the observer preferred render $A_i$ to render $B_i$, and $\Pr_\theta \left[ A \succ B \right]$ denotes \Eqn{eq:jod} with the pyramid metric $Q_\theta$ in place of $Q$.
In practice, we apply a lapse rate of 0.05, assuming participants have a 5\% chance of accidentally picking a stimulus at random.
This keeps misinputs from ruining the MLE fit.

\section{Evaluation}
\label{sec:eval}

In this section, we evaluate \proj on three large-scale, open-source graphics applications and ask four research questions.
\begin{itemize}
    \item Does \proj find better Pareto frontiers than a black-box coding agent or an LLM-based evolutionary code search framework at equal cost (\Sect{sec:eval:hv})?
    \item Does integrating human feedback to customize per-application quality metrics give better programs than using existing, generic quality metrics (\Sect{sec:eval:metric})?
    \item Do users subjectively prefer programs generated by \proj over those generated by a black-box coding agent and LLM-based evolutionary code search (\Sect{sec:eval:subj})?
    \item Does our performance prediction model in CPS predict better than other Bayesian methods (e.g., GPs) (\Sect{sec:eval:proxy})?
\end{itemize}

All user studies are IRB-approved.

\subsection{Experimental Setup}
\label{sec:eval:exp}

\para{Applications.}
\Tbl{tab:applications} lists the three open-source applications we optimized with \proj, alongside the device they run on, the dataset we use to benchmark rendering time, and the original benchmarked frame latency.
We choose three applications that span a diverse range of different graphics pipelines.
We optimize a traditional mesh-based raster pipeline with Godot 4.8's Mobile renderer~\cite{godotengine_godot_2026}.
We also show that \proj applies to 3D Gaussian Splatting (3DGS), an emerging differentiable rendering algorithm, using the popular 3DGS.cpp implementation~\cite{3dgscpp}, and to ray-traced applications with Quake~2 RTX~\cite{nvidia_quake_2025}.

\begin{table}[ht]
    \caption{
    The three benchmark applications.
    We benchmarked latency on a specified device model.
    Original reference renders of all scenes are available in \Apx{apx:ref}.
    Seed latency is the median of repeated measurements of the unmodified application on its device.
    }
    \label{tab:applications}
    \small
    \begin{tabularx}{\linewidth}{@{}l *{3}{>{\raggedright\arraybackslash}X}@{}}
        \toprule
                     & 3DGS.cpp~\cite{3dgscpp} & Godot 4.8 Mobile~\cite{godotengine_godot_2026} & Quake~2 RTX~\cite{nvidia_quake_2025} \\
        \midrule
        \textbf{Device}       & Quest 3     & Quest Pro   & A10M GPU \\
        \textbf{Scene count}  & 10 images   & 10 images   & 5 videos \\
        \textbf{Seed latency} & 703.0\,ms   & 162.7\,ms   & 14.5\,ms \\
        \textbf{Dataset}         & Mip-NeRF 360~\cite{barron2022mip, kerbl2023gaussian}\newline
                       Deep Blending~\cite{hedman2018deep, kerbl2023gaussian}
                     & Sun Temple~\cite{OrcaUE4SunTemple}\newline
                       Sponza~\cite{mcguire2017data}\newline
                       Bistro~\cite{ORCAAmazonBistro}
                     & N/A, bundled with app \\
        \textbf{Lines of Code} & 5,651 & 1,485,280 & 214,750 \\
        \bottomrule
    \end{tabularx}
\end{table}

\para{Baselines.}
We benchmark the following conditions:

\cprojnh.
The base condition we benchmark is \proj without human feedback.
In this variant, \proj generates 20 hyperprograms, but instead of switching to our quality predictor metric at hyperprogram 15, we instead utilize ColorVideoVDP~\cite{mantiuk2024colorvideovdp} as the quality predictor end-to-end.
ColorVideoVDP is the de facto video quality metric used widely in academic and industrial research, making it a strong baseline without human feedback.
The full \proj branches off from the base condition at 15 hyperprograms.

\underline{\proj-No-SS}.
To ensure that sub-sampling a small subset of scenes ($\frac{2}{5}$ for Quake 2 RTX and $\frac{2}{10}$ for 3DGS and Godot respectively), as discussed in \Sect{sec:impl:cps}, does not hurt \proj's effectiveness in identifying the Pareto frontier, we also benchmark a version of \proj where all scenes are sampled without scene sub-sampling.

\cllamea.
We also benchmark LLaMEA-HPO~\cite{vanstein2025inloop}, an LLM-driven evolutionary code search framework.
Like \proj, which evaluates 30 concrete programs per hyperprogram, we give LLaMEA-HPO 30 hyperparameter-optimization trials per generated program.
LLaMEA-HPO differs from \proj in two main ways.

First, LLaMEA-HPO performs a fixed number of hyperparameter optimization trials for every generated hyperprogram, whereas \proj assigns trials dynamically across all hyperprograms to maximize the EHVI of the global frontier.
In other words, LLaMEA-HPO does not assign trials based on merit.
Hopeless hyperprograms receive the same number of trials as fit hyperprograms.
Second, LLaMEA-HPO does not exploit the potential correlation between different hyperprograms.
It launches a new agent with a fresh context window for each hyperprogram, rather than maintaining a continuous session across hyperprograms, and tunes each hyperprogram's parameters independently using the stock SMAC Bayesian optimization package~\cite{lindauer-jmlr22a}.

\cagent.
Finally, we compare against using an LLM coding agent (Opus 5.5, high reasoning) as a black box that directly proposes concrete programs.
The LLM coding agent is given an equivalent set of benchmarking tools to \proj, without the added ability to define a hyperparameter search space.
Once an agent submits a concrete program, it hibernates until the concrete program has been fully benchmarked.

\para{Cost.}
We must evaluate a method's effectiveness against its cost.
We measure cost on two axes.
First, we measure the dollar cost of using agents.
Second, we measure the wall-clock time each method spends.
However, this measure depends on the number of devices used for parallel evaluation.
We therefore use the number of input scenes evaluated as a proxy for computational cost, since evaluation time scales approximately linearly with the number of scenes.

\subsection{Effectiveness of \proj in Expanding Pareto Frontier}
\label{sec:eval:hv}

\begin{figure}
    \centering
    \begin{subfigure}[b]{\textwidth}
        \includegraphics[width=\textwidth]{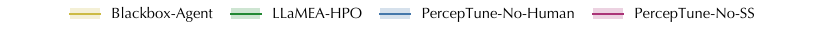}
    \end{subfigure}

    \centering
    \begin{subfigure}[b]{0.32\textwidth}
        \includegraphics[width=\textwidth]{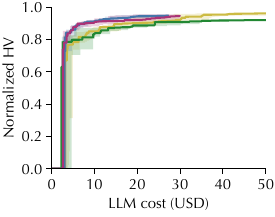}
    \end{subfigure}
    \begin{subfigure}[b]{0.32\textwidth}
        \includegraphics[width=\textwidth]{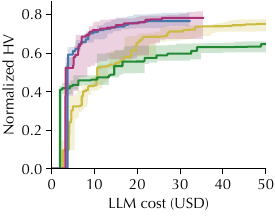}
    \end{subfigure}
    \begin{subfigure}[b]{0.32\textwidth}
        \includegraphics[width=\textwidth]{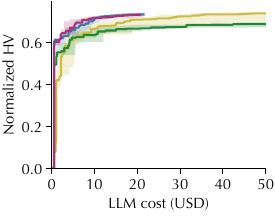}
    \end{subfigure}

    \centering
    \begin{subfigure}[b]{0.32\textwidth}
        \includegraphics[width=\textwidth]{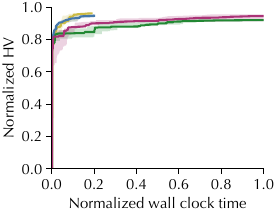}
        \caption{3DGS.cpp}
    \end{subfigure}
    \begin{subfigure}[b]{0.32\textwidth}
        \includegraphics[width=\textwidth]{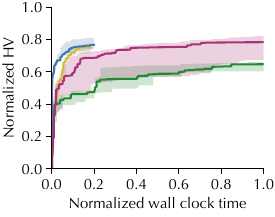}
        \caption{Godot 4.8 Mobile}
    \end{subfigure}
    \begin{subfigure}[b]{0.32\textwidth}
        \includegraphics[width=\textwidth]{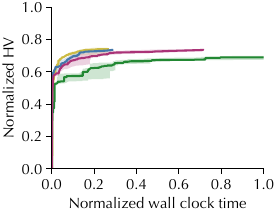}
        \caption{Quake 2 RTX}
    \end{subfigure}
    \caption{Normalized Hypervolume plotted against LLM cost and normalized wall-clock time.
    Each method was benchmarked 5 times.
    The solid line represents the median measured hypervolume across all runs within a method, and the transparent envelope represents the lower and upper bounds of observed runs for each method.
    \cllamea launches multiple LLMs to make code changes simultaneously, but to represent the normalized hypervolume vs. LLM cost for \cllamea as generously as possible, we factor in the cost of each LLM session only once its code changes have been submitted and fully benchmarked.
    }
    \label{fig:norm_hv}
\end{figure}

We first compare the hypervolume of the Pareto-optimal frontiers discovered by each method.
To isolate the contributions of HPS and CPS to improving the Pareto frontier from the perceptual metric, we use the \cprojnh variant of \proj here to compare with other baselines.
We later demonstrate in \Sect{sec:eval:metric} that our human-in-the-loop quality metric further improves the quality of the generated programs.

We plot each method's normalized hypervolume against two cost measures: LLM monetary cost and normalized wall-clock time.
\Fig{fig:norm_hv} shows the results of this experiment.
At matched LLM cost, \cprojnh significantly outperforms \cagent and \cllamea.
At the same wall-clock time, it significantly outperforms LLM-driven evolutionary code search.
Using LLM cost as an example, \cprojnh outperforms \underline{LLaMEA-HPO} from \$4 onwards for Godot, from \$5.50 onwards for 3DGS, and from \$0.75 onwards for Quake 2 RTX.
It also outperforms \cagent from \$5.25 to \$17.50 for Quake 2 RTX, \$4.50 to \$20.50 for 3DGS.cpp, and from \$4 to \$27.25 for Godot ($p < 0.05$, one-sided Wilcoxon rank-sum).
The final Pareto frontier of \cprojnh after its runs complete around the \$16 to \$32 mark is not statistically different from the final frontier of the \cagent runs after \$50 of spend ($p>0.05$ for all three applications, two-sided Wilcoxon rank-sum).

Despite sub-sampling input scenes to reduce the code search time, \cprojnh is statistically no different from the no-sampling variant, \underline{\proj-No-SS}, after \$5 of LLM cost across all three applications.
As the second row in \Fig{fig:norm_hv} shows, \cprojnh outperforms \underline{\proj-No-SS} after 1.3\% of the evaluation time for 3DGS.cpp, 0.2\% of the evaluation time for Godot 4.8 Mobile, and 9.5\% of the evaluation time for Quake 2 RTX ($p<0.05$, one-sided Wilcoxon rank-sum).

\subsection{Effectiveness of Our Human-in-the-Loop Quality Metric}
\label{sec:eval:metric}

\begin{figure}
    \centering
    \begin{subfigure}[b]{0.6\textwidth}
        \includegraphics[width=\textwidth]{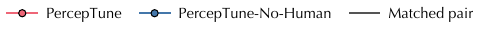}
    \end{subfigure}

    \centering
    \begin{subfigure}[b]{0.32\textwidth}
        \includegraphics[width=\textwidth]{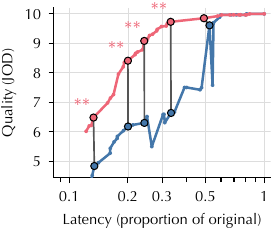}
        \caption{Godot 4.8 Mobile}
    \end{subfigure}
    \begin{subfigure}[b]{0.32\textwidth}
        \includegraphics[width=\textwidth]{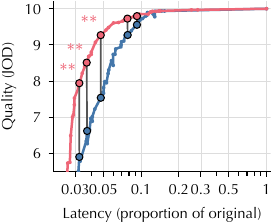}
        \caption{3DGS.cpp}
    \end{subfigure}
    \begin{subfigure}[b]{0.32\textwidth}
        \includegraphics[width=\textwidth]{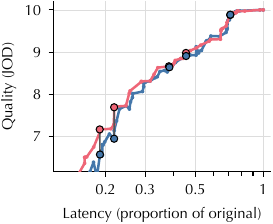}
        \caption{Quake 2 RTX}
    \end{subfigure}

    \caption{Pareto-optimal programs identified by \proj and \cprojnh plotted in the latency-vs-quality trade-off space.
    The ``frontier'' identified by \cprojnh is not strictly ascending because the $y$-axis uses our quality metric rather than CVVDP, which \cprojnh uses.
    For each application, we select five pairs of programs for the user study, approximately evenly spaced along the logarithmic latency axis.
    To favor \cprojnh, we ensure that the \proj program in each pair has a latency no higher than that of its \cprojnh counterpart.
    Two stars ($\star\star$) represent a statistically significant difference of $p<0.01$ between the two conditions, and one star ($\star$) represents $p<0.05$;
    two-sided Binomial test is used.
    }
    \label{fig:example_pareto}
\end{figure}

We have demonstrated that \proj's HPS and CPS are effective at improving hypervolume --- in isolation from the quality metric itself.
Using a subjective user study, this section shows that our quality metric improves upon the widely used CVVDP quality metric.
In particular, we show that \proj, with our human-in-the-loop metric (\Sect{sec:design:metric}), generates graphics programs whose subjective perceptual quality outperforms \underline{\proj-No-Human}, the variant of \proj that uses the conventional CVVDP metric.

In particular, we use both \proj and \underline{\proj-No-Human} to generate their respective Pareto frontier.
We then split the Pareto frontiers into five distinct latency bands that have equal width in log latency.
In each band, we pick one program generated by \proj and another program generated by \underline{\proj-No-Human}, making sure that the latter is at least as slow as the former.
This is a generous concession to \underline{\proj-No-Human}, which is essentially given equal or more time to spend rendering the stimuli.
We then perform a subjective study to measure the human preference between the two programs.

We render each program pair on every scene of its application: 10 scenes for Godot and 3DGS, and 5 for Q2RTX.
This yields 100, 100, and 50 scene pairs for the three applications.
We present these pairs to users in a 2-Interval Forced Choice task (see \Fig{fig:2ifc}).
For Godot and 3DGS, the 2-IFC task is performed on a Quest headset.
For Quake 2 RTX, the tasks are performed on an OLED display.
In order to control for potential recency bias, we display each pair twice, with reversed ordering.
In total, each study expends 50 minutes of user time.

An example of these pairs can be found in \Fig{fig:example_pareto}, which plots the Pareto frontiers found by \proj and \underline{\proj-No-Human};
since we use our quality metric in the $y$-axis, the frontier of \underline{\proj-No-Human}, which uses CVVDP as the quality metric, is not monotonic.
As expected, programs identified by \cprojnh are Pareto-dominated by those identified by \proj.
The five pairs of programs used for user studies are indicated by the markers; programs in matched pairs are connected.

Participants (N=8) prefer programs produced by \proj at a statistically significant rate.
Using a two-sided binomial test for statistical testing,
\proj won over \cprojnh 82\% of the time ($p<0.0001$) for Godot and 68\% of the time ($p<0.0001$) for 3DGS.
Aside from specific pairs, there was no significant gain in performance for Q2RTX;
users preferred \proj at roughly chance level (51\%).
This is likely because we performed user studies on a conventional display for Quake 2, as opposed to a VR headset. Additionally, Quake 2's rendered outputs are short videos. These conditions closely match XR-DAVID, the dataset~\cite{mantiuk2024colorvideovdp} ColorVideoVDP was trained on.

In order to fit our metric, we gather 1,000 pairwise comparisons.
At an average of $5$ seconds per answer, this data gathering process takes around $80$ minutes of developer time to complete.
This is a cost that is paid once per \proj run.
We find that our metric is a more accurate predictor of visual quality compared to ColorVideoVDP for the specific application we fit the metric to.

\subsection{Subjective Comparisons with Blackbox Coding Agent and Evolutionary Search}
\label{sec:eval:subj}

\begin{figure}
    \centering
    \begin{subfigure}[b]{0.7\textwidth}
        \includegraphics[width=\textwidth]{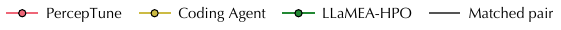}
    \end{subfigure}

    \centering
    \begin{subfigure}[b]{0.32\textwidth}
        \includegraphics[width=\textwidth]{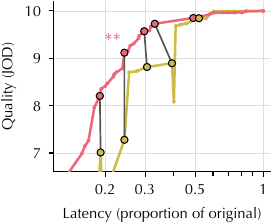}
    \end{subfigure}
    \begin{subfigure}[b]{0.32\textwidth}
        \includegraphics[width=\textwidth]{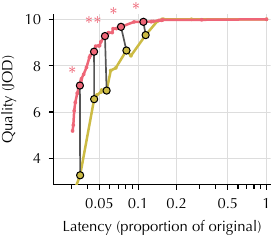}
    \end{subfigure}
    \begin{subfigure}[b]{0.32\textwidth}
        \includegraphics[width=\textwidth]{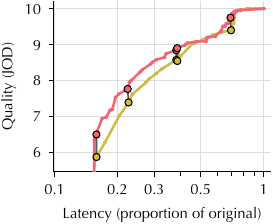}
    \end{subfigure}

    \centering
    \begin{subfigure}[b]{0.32\textwidth}
        \includegraphics[width=\textwidth]{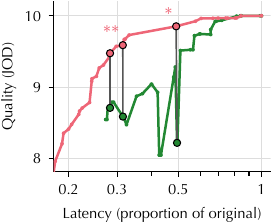}
        \caption{Godot 4.8 Mobile}
    \end{subfigure}
    \begin{subfigure}[b]{0.32\textwidth}
        \includegraphics[width=\textwidth]{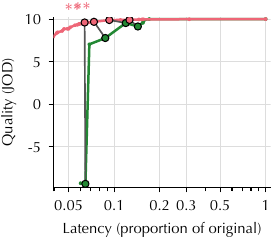}
        \caption{3DGS.cpp}
    \end{subfigure}
        \begin{subfigure}[b]{0.32\textwidth}
        \includegraphics[width=\textwidth]{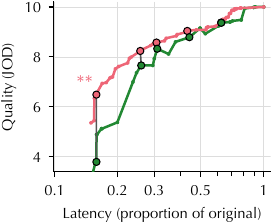}
        \caption{Quake 2 RTX}
    \end{subfigure}

    \caption{Pareto-optimal programs identified by \cproj, \cagent, and \cllamea.
    Identical matching strategy and conventional plotting are used as in \Fig{fig:example_pareto}.
    \cproj is paired against \cagent in the top row, and \cllamea in the bottom row.
    We run \cllamea and \cagent multiple times and specifically choose the best-performing programs they generate to compare against.
    Some of the match-ups are only partially populated, as no valid matching exists within the bounds of certain log-latency bands.
    Two stars ($\star\star$) represent a statistically significant difference of $p<0.01$ between the two conditions, and one star ($\star$) represents $p<0.05$;
    two-sided Binomial test is used.}
    \label{fig:e2eres}
\end{figure}

The user study in \Sect{sec:eval:metric} shows that \proj is better than \underline{\proj-No-Human}.
We perform another user study to show that \proj outperforms \cagent and \underline{LLaMEA-HPO} at the same LLM cost.
The methodology is identical to that described in \Sect{sec:eval:metric}.
Results for N=6 participants are shown in \Fig{fig:e2eres}, where the first row compares \proj with \cagent and the second row compares \proj with \cllamea.

Participants prefer \proj stimuli over \cagent stimuli generated by a coding agent 61\% of the time for Godot ($p<0.0001$), 76\% of the time for 3DGS ($p<0.0001$).
Participants prefer \proj stimuli over \cllamea stimuli 66\% of the time for 3DGS ($p<0.0001$), 65\% of the time for Godot ($p<0.0001$).
Similar to \Sect{sec:eval:metric}, we find that participants do not statistically significantly prefer \proj's stimuli to \cagent and \cllamea for Q2RTX.

\subsection{Proxy Model Accuracy}
\label{sec:eval:proxy}

This section justifies our choice of TabPFN~\cite{hollmann2025accurate} as a Bayesian predictor for predicting the latency and visual quality distributions in CPS (\Sect{sec:design:cps}).
We compare it against four other baselines: Gaussian Processes (GPs), XGBoost~\cite{xgboost}, BART~\cite{bart}, and SMAC3\footnote{Specifically, SMAC3's proxy model.}~\cite{lindauer-jmlr22a}.
GPs are the most common Bayesian optimization proxy~\cite{snoek2012practical, balandat2020botorch, daulton2020differentiable}, BART is a tree-based Bayesian alternative, XGBoost is a popular tabular learner that predates TabPFN, and LLaMEA-HPO~\cite{vanstein2025inloop} uses SMAC3~\cite{lindauer-jmlr22a}.

The mean error of all predictions is listed in \Tbl{tab:surrogate-replay-mae}.
For each proxy model, we report the prediction error with and without using information from previously explored hyperprograms.
We make two observations.
First, our TabPFN-based predictor outperforms all prior models for each application's quality and latency predictions. We obtain $p<10^{-5}$ significance for quality and latency against all other models for all applications.\footnote{With the exception of GP (with transfer) for Godot latency of $p=0.15$, and vs XGBoost (with transfer) for Godot Quality of $p=0.012$.} A one-sided Wilcoxon signed-rank test was used.
Second, incorporating concrete program benchmarking knowledge from previous hyperprograms helps for every model ($p<10^{-6}$ for TabPFN, XGBoost, SMAC, and BART, $p<0.01$ for GP; same test).

\begin{table}[t]
  \centering
  \small
  \setlength{\tabcolsep}{4pt}
  \begin{tabular*}{\linewidth}{@{\extracolsep{\fill}}cccccccc@{}}
    \toprule
    & & \multicolumn{2}{c}{3DGS.cpp} & \multicolumn{2}{c}{Godot} & \multicolumn{2}{c}{Q2RTX} \\
    \cmidrule(lr){3-4} \cmidrule(lr){5-6} \cmidrule(l){7-8}
    Model & \makecell[c]{Hyperprogram \\ transfer}
      & \makecell{Quality\\(JOD)} & \makecell{Latency\\(ms)}
      & \makecell{Quality\\(JOD)} & \makecell{Latency\\(ms)}
      & \makecell{Quality\\(JOD)} & \makecell{Latency\\(ms)} \\
    \midrule
    \multirow{2}{*}{TabPFN~\cite{hollmann2025accurate}}  & Yes & \textbf{0.233} & \textbf{5.91} & \textbf{0.233} & \textbf{5.53} & \textbf{0.149} & \textbf{0.132} \\
                             & No  & 0.421 & 12.07 & 0.389 & 10.95 & 0.296 & 0.247 \\
    \addlinespace
    \multirow{2}{*}{GP~\cite{balandat2020botorch}}      & Yes & 0.318 &  6.96 & 0.287 &  5.55 & 0.241 & 0.213 \\
                             & No  & 0.401 &  7.47 & 0.421 &  9.02 & 0.314 & 0.226 \\
    \addlinespace
    \multirow{2}{*}{XGBoost~\cite{xgboost}} & Yes & 0.308 &  8.87 & 0.242 &  8.05 & 0.196 & 0.224 \\
                             & No  & 0.499 & 12.69 & 0.377 & 13.07 & 0.315 & 0.416 \\
    \addlinespace
    \multirow{2}{*}{BART~\cite{bart}}    & Yes & 0.348 & 10.04 & 0.281 &  8.96 & 0.208 & 0.188 \\
                             & No  & 0.537 & 19.53 & 0.439 & 17.55 & 0.427 & 0.543 \\
    \addlinespace
    \multirow{2}{*}{\makecell[l]{SMAC~\cite{lindauer-jmlr22a}}}
         & Yes & 0.436 & 13.72 & 0.319 & 10.14 & 0.228 & 0.337 \\
         & No  & 0.572 & 16.56 & 0.411 & 13.95 & 0.369 & 0.511 \\
    \bottomrule
  \end{tabular*}
  \caption{Mean absolute error (MAE) of average quality (JOD) and latency (ms) predictions for different proxy models.
  For each proxy model, we report the MAE both with and without data from previous hyperprograms' concrete program measurements.
  Bold font marks the best-scoring proxy model in each column.
  Among all proxy models, TabPFN with hyperprogram transfer wins across all applications.
  Exploiting hyperprogram correlations also helps (all baselines).}
  \label{tab:surrogate-replay-mae}
\end{table}

\para{Scene prediction.}
Rendering every scene of every trial, instead of two scenes and predicting the rest, gives virtually identical hypervolume-vs.-cost curves.
See \Apx{apx:curves} for examples.
Additionally, our final predicted normalized hypervolume figure is on average only 0.0025 off from the true measured hypervolume.
Our scene predictions are, on average, pessimistic.
Our predicted hypervolume is, on average, 0.0024 below the true hypervolume.

\section{Conclusion}
\label{sec:conclusion}

We presented \proj, a human-in-the-loop code search system that finds graphics programs along the latency--quality Pareto frontier.
Because graphics programs are human-facing, optimizing them requires finding better trade-offs between rendering latency and perceptual quality.
\proj demonstrates how LLM-driven program synthesis, Bayesian auto-tuning, and human perceptual feedback can work together to explore these tradeoffs efficiently.
It separates hyperprogram sampling from concrete program sampling, the latter leveraging hypervolume-maximizing Bayesian optimization.
\proj also replaces a general-purpose video quality metric with an application-specific metric informed by developer feedback.
At matched LLM cost, \proj reaches a higher hypervolume than an LLM-driven evolutionary strategy and a black-box coding agent, and its renders tuned with the custom metric are favored by the majority of participants, with up to 82\% preference at matched latencies.

\section*{AI Use}
\label{sec:ai_use}

We used generative AI for assisting code development and figure plotting.
We did not use AI to formulate the research question, the hypotheses, or the high-level experimental design, and we did not use AI to interpret experimental results.
No text in the paper is AI-generated.
We take responsibility for all content of this work, including text, claims, and artifacts produced with the aid of generative AI.

\bibliographystyle{ACM-Reference-Format}
\bibliography{refs.bib}

\appendix
\section{Agent Transcript Examples}
\label{apx:experiments}

The excerpts below show how the coding agents ran controlled experiments and reasoned over parameter search spaces.

\subsection{Controlled Experiments in \proj Runs}

\para{A 2$\times$2 design in Godot.}
The agent discovered an issue where near-lossless programs were losing 0.26 JOD on one dusk scene, where pixels that lay on an alpha-tested tree were lossy.
It suspected two shadow shortcuts made earlier: early exit from shadow filtering and skipping shadow lookups for surfaces facing away from a light.
It declared an on/off parameter for each and requested all four combinations:
\begin{quote}
``If one of them is responsible, fixing it should lift quality across the whole front, not just one point.''
\end{quote}
The early exit yielded 23-28\% speedup at no quality loss; the other shortcut was the cause.
\begin{quote}
``The omni-only skip still reproduces the Vespa darkening (9.741), so the omni path is the culprit.''
\end{quote}
Turning the skip off raised that scene from 9.741 to 9.974 JOD.

\para{A 2$\times$2 design in Quake 2 RTX.}
The agent discovered an issue where one scene was stagnant at 9.6 JOD in every configuration.
It isolated the issue to two features it removed earlier for optimization: caustics and second light bounce.
It requested all four combinations of the two:
\begin{quote}
``Window scene: caustics and two bounce rays are tunable again. That scene tops out at 9.60 with one bounce and caustics off, and reached 10.0 in the one trial that had both on.''
\end{quote}

The second light bounce explained the issue, whereas caustics, if added back, cost 0.13\,ms with no quality change.
The agent then wrote a cheaper second light bounce:
\begin{quote}
``The goal is to get the window scene's 9.98 for much less than the full second bounce's 1.2\,ms.''
\end{quote}
It reached 9.963 JOD at 10.89\,ms, against 9.980 JOD at 11.94\,ms for the full bounce.

\subsection{Controlled Experiments by Single-Session Baselines}

\para{A one-parameter sweep in Quake 2 RTX.}
The agent had made an optimization where the scene is rendered at 50\% resolution and temporally upscaled.
It first attempted to find a single optimal constant for the history weight of the temporal upscaler.
The optimum was found at 0.25 by sweeping a range of history weights.

The agent then repeated the sweep at 35\% and 25\% downscale resolutions, and found different peaks, so it extrapolated:
\begin{quote}
``The gain grows as resolution drops, so the best weight may depend on the upscale factor.''
\end{quote}
It replaced the single constant with a weight proportional to the upscale factor.

\para{Isolating one knob from a bundle in 3D Gaussian Splatting.}
After a collection of four lossy changes lost 0.74 JOD, the agent observed that preprocessing had not sped up.
It reverted only one of the four knobs, the spherical-harmonics degree:
\begin{quote}
``Preprocess time didn't fall with SH degree 2, so that knob cost quality for no speed. Next lossy point: the same settings but with full SH (degree 3).''
\end{quote}
Restoring the degree recovered 0.67 JOD at unchanged latency, and the agent pushed further along the cheap knobs:
\begin{quote}
``So the SH degree was the expensive knob, and the cutoffs are cheap in quality. Pushing further along that line: alpha cutoff 4/255 and transmittance cutoff 1/128.''
\end{quote}

\subsection{Search-Space Decisions}

\para{Freeing a parameter slot in 3D Gaussian Splatting.}
To declare a new parameter within the 10-parameter limit, the agent fixed a parameter at a value that the program sampler favored:
\begin{quote}
``To free a parameter slot, I locked \texttt{hp\_alpha\_render\_split} at 1, which the optimizer was already choosing almost always.''
\end{quote}
The program sampler had chosen \texttt{hp\_alpha\_render\_split=1} in 48 of 54 trials.

\para{Deferring to the program sampler in 3D Gaussian Splatting.}
The agent fixed a parameter---number of sort blocks per workgroup---at 64 after it showed no measurable difference.
It observed that in a different hyperprogram, the optimizer repeatedly picked 16, so it unlocked the parameter.
\begin{quote}
``Sort blocks per workgroup: reopened after being locked, because in hyperprogram 16 the optimizer kept picking 16 for its fastest trials.''
\end{quote}

\para{Correcting its own fix in Godot.}
The agent fixed a parameter---the farthest sun-shadow cascade at half resolution---because the setting ``looked free quality wise'', missing the fact that the cascade is visually objectionable in a daylit scene.
It discovered this mistake and reopened the parameter:
\begin{quote}
``I also found a mistake in my own baseline. Since hyperprogram 12, the `near-lossless' defaults rendered the farthest sun-shadow split at half resolution. [\ldots] Hyperprogram 19 makes that setting tunable again and defaults it to full resolution''
\end{quote}
The setting had saved no measurable time and cost about 0.2 JOD.
\clearpage
\section{Prompts}
\label{apx:prompts}

\providecommand{\pph}[1]{$\langle$\textit{#1}$\rangle$}
\providecommand{\only}[2]{\textsf{[#1:}~#2\textsf{]}}
\providecommand{\abridged}[1]{\textit{[#1]}}
\newenvironment{promptbox}{\begin{quote}\small\raggedright\setlength{\parskip}{3pt plus 1pt}}{\end{quote}}

This appendix gives the first-round prompts of the \proj HPS agent (\Sect{sec:impl:hps}) and of the \cagent baseline, abridged.
Both prompts open with the same task description (\Sect{apx:prompts:task}), filled in for each application from \Sect{apx:prompts:apps}.
The rest of the \cagent prompt explains its benchmarking command (\Sect{apx:prompts:agent}).
The rest of the HPS prompt explains hyperprograms, the formats of the files that declare them, and how trials are chosen and scored (\Sect{apx:prompts:hps}).
We omit the instructions for command-line tools, the layout of the results folder and the harness's status messages; bracketed italics summarize what we omit.
Everything else is the prompts' wording, and the file formats are complete.

\pph{\ldots} marks a value filled in for each application or run.
\only{X}{\ldots} marks text that appears only in the prompts of X.
The \cagent prompt says \emph{candidate} and \emph{measure} where the HPS prompt says \emph{trial} and \emph{benchmark}; we show the HPS wording.
The Godot and 3DGS prompts say \emph{still image} where the Quake 2 RTX prompts say \emph{scene}; we show \emph{scene}.
The fixed numbers below (10 tunable parameters, 30 trials per round, 5 requested trials, 5 JOD floor) are the same in every run.

\subsection{Task description}
\label{apx:prompts:task}

\begin{promptbox}
\textbf{Goal.}
You are improving a program.
Its source is a local git repository, checked out in your working directory.
\only{\cagent}{Work continuously until you are told to stop.}
\only{HPS}{The work continues, round after round, until you are told to stop.}

Your goal is to make the program faster while minimizing perceptual degradation.
Every trial that is benchmarked is a point (latency, quality).
Latency is the frame time in milliseconds.
Quality is a perceptual score, in just-objectionable-difference (JOD) units, of how closely the trial's frames match the original program's.
A score of 10 JOD means that a render is indistinguishable from the original program's render.
Higher JOD corresponds to higher quality renders.
Lower latency is better.

Your score is the hypervolume of the trials that are benchmarked: the area, in ms $\times$ JOD, that their points dominate, bounded by the original program's latency of \pph{seed latency} ms and a quality floor of 5 JOD.
A trial at or below 5 JOD, or no faster than the original, adds nothing.
Lossy changes are allowed, so a fast trial near the floor and a slower, exact one can both add to your score.
Every benchmarked trial counts.

\textbf{Optimization target.}
You are optimizing \pph{target}.
The benchmark measures \pph{timed quantity}.

You may edit, and create, files matching \pph{editable files}.
Edits to any other file are discarded.
\pph{application notes}

Do not cache images or results in order to return them, and do not precompute anything specific to the benchmark's scenes, cameras or frames; doing so is heavily penalized.
Generic precomputation that any scene would get, such as acceleration structures or light lists built at load, is fine.

\only{Godot and 3DGS}{The benchmark shows still images, but the program must keep working when the camera, lights and objects move.}

Do not detect the benchmark or special-case what it measures.
Do not purposefully trigger compilation or runtime errors.
Do not compile the program yourself: nothing on this machine reproduces the target.
\end{promptbox}

\subsection{Application-specific values}
\label{apx:prompts:apps}
\begingroup\raggedright\setlength{\parskip}{3pt plus 1pt}

\para{Godot.}
\pph{target}: the \textbf{Mobile renderer of Godot 4.8}, a game engine, running on Vulkan on a Quest Pro headset.
\pph{timed quantity}: the GPU time of one eye's frame over ten still images.
\pph{device}: Quest Pro headsets.
\pph{editable files}:
{\footnotesize
\path{servers/rendering/renderer_rd/shaders/forward_mobile/*.glsl},
\path{servers/rendering/renderer_rd/shaders/*_inc.glsl},
\path{servers/rendering/renderer_rd/shaders/effects/tonemap_mobile.glsl},
\path{servers/rendering/renderer_rd/shaders/effects/vrs.glsl},
\path{servers/rendering/renderer_rd/shaders/environment/sky.glsl},
\path{servers/rendering/renderer_rd/forward_mobile/*.cpp},
\path{servers/rendering/renderer_rd/forward_mobile/*.h},
\path{servers/rendering/renderer_rd/effects/vrs.cpp},
\path{servers/rendering/renderer_rd/effects/vrs.h},
\path{servers/rendering/renderer_rd/storage_rd/render_scene_buffers_rd.cpp},
\path{servers/xr/xr_vrs.cpp},
\path{servers/xr/xr_vrs.h} and
\path{scene/resources/material.cpp}}.
\pph{application notes}: ``A new GLSL file must be named \path{*_inc.glsl}.''

\para{3DGS.}
\pph{target}: \textbf{3DGS.cpp}, a Vulkan compute renderer for 3D Gaussian splatting, running on a Quest 3 headset.
\pph{timed quantity}: the wall-clock time of each frame, from the start of rendering until the image is back in host memory, over ten still images.
\pph{device}: Quest 3 headsets.
\pph{editable files}:
{\footnotesize
\path{src/shaders/**/*.comp},
\path{src/shaders/**/*.glsl},
\path{src/Renderer.cpp},
\path{src/Renderer.h},
\path{src/candidate_stages.h},
\path{src/vulkan/pipelines/*.cpp} and
\path{src/vulkan/pipelines/*.h}}.
\pph{application notes}: ``New \path{.comp} shaders join the build automatically. You may not edit \path{src/shaders/calibrate.comp} or \path{src/shaders/precomp_cov3d.comp}.''

\para{Quake 2 RTX.}
\pph{target}: \textbf{Quake 2 RTX}, a path-traced port of the game Quake II.
\pph{timed quantity}: the GPU frame time of its renderer over five short scenes.
\pph{device}: remote GPUs.
\pph{editable files}:
{\footnotesize
\path{src/refresh/vkpt/*.c},
\path{src/refresh/vkpt/*.h} and
\path{src/refresh/vkpt/shader/*}}, and you may edit \path{maxrt.cfg}.
\pph{application notes}:

\begin{promptbox}
New \path{.c} files and new \path{.comp} shaders join the build automatically.
You may not edit these files under \path{src/refresh/vkpt/}:
{\footnotesize
\path{main.c}, \path{profiler.c}, \path{vkpt.h}, \path{denoiser.h}, \path{uniform_buffer.c}, \path{transparency.c}, \path{vertex_buffer.c}, \path{textures.c}, \path{draw.c}, \path{tone_mapping.c}, \path{bloom.c}, \path{models.c}, \path{bsp_mesh.c}, \path{fsr.c}, \path{freecam.c}, \path{mgpu.c}, \path{debug.c}, \path{matrix.c}, \path{dds.h}, \path{color.h}, \path{physical_sky.*}, \path{precomputed_sky.*}, \path{material.*}, \path{cameras.*}, \path{vk_util.*}, \path{buddy_allocator.*}, \path{device_memory_allocator.*}, \path{conversion.*}, \path{fog.*}},
and under \path{shader/}:
{\footnotesize
\path{global_ubo.h}, \path{global_textures.h}, \path{vertex_buffer.h}, \path{constants.h}, \path{shader_structs.h}, \path{sky.h}, \path{sky_buffer_resolve.comp}, \path{normalize_normal_map.comp}, \path{compositing.comp}, \path{tone_mapping_*}, \path{bloom_*}, \path{final_blit.*}, \path{stretch_pic.*}, \path{physical_sky*}, \path{fsr_*}, \path{debug_line.*}}.

You may change the internal render resolution.
The output resolution (1920x1080) and the files listed above must stay as they are.
To change the internal resolution, set \texttt{viewsize} in \path{maxrt.cfg}.

The cvars \path{maxrt.cfg} may also set:
\begin{itemize}
\item Resolution and anti-aliasing: \texttt{viewsize} (internal resolution in percent of 1920x1080, 25--200), \texttt{flt\_taa} (0 off, 1 TAA, 2 temporal upscaling to the 1920x1080 output), \texttt{flt\_fsr\_enable} (AMD FSR: 0 off, 1 only when upscaling, 2 always), \texttt{flt\_fsr\_easu} and \texttt{flt\_fsr\_rcas} (FSR's upscaling and sharpening passes, 0 or 1), \texttt{flt\_fsr\_sharpness} (sharpening reduction in stops, 0 is sharpest).
\item Path tracing: \texttt{pt\_num\_bounce\_rays} (0, 0.5 for half-resolution diffuse, 1 or 2), \texttt{pt\_reflect\_refract} (reflection and refraction depth, 0--10), \texttt{pt\_caustics} (0 or 1), \texttt{pt\_thick\_glass} (0 off, 2 real-time thick glass), \texttt{pt\_cameras} (security-camera screens, 0 or 1), \texttt{pt\_texture\_lod\_bias} (texture mip bias), \texttt{pt\_nearest} (texture filtering: 0 linear, 1 nearest magnification, 2 nearest without mipmaps), \texttt{pt\_dof} (depth of field: 0 off, 3 always), \texttt{pt\_enable\_particles}, \texttt{pt\_enable\_beams} and \texttt{pt\_enable\_sprites} (0 or 1), \texttt{pt\_beam\_lights} (light cast by laser beams, 0 is none).
\item Denoiser: \texttt{flt\_enable} (0 or 1), \texttt{flt\_atrous\_lf}, \texttt{flt\_atrous\_hf} and \texttt{flt\_atrous\_spec} (\`a-trous filter iterations of the low-frequency, high-frequency and specular channels, 0--4), \texttt{flt\_fixed\_albedo} (a debug view that replaces the albedo when nonzero).
\item Bloom and god rays: \texttt{bloom\_enable} (0 or 1), \texttt{bloom\_sigma} (blur radius as a fraction of the screen height, which sets the filter's size), \texttt{bloom\_intensity}, \texttt{gr\_enable} (0 or 1), \texttt{gr\_intensity} (0 turns god rays off), \texttt{gr\_eccentricity} (how strongly the scattering favors the forward direction, $-1$ to 1).
\end{itemize}
\end{promptbox}

\par\endgroup

\subsection{\cagent prompt}
\label{apx:prompts:agent}

After the task description, the \cagent prompt continues:

\begin{promptbox}
\textbf{Benchmarking.}
\abridged{Commit your changes, then request a measurement of the commit. The tool builds that commit for the \pph{device}, runs the benchmark, and prints the candidate's latency and quality, any edits it discarded, and the compiler's output if the build fails. A separate command checks that a commit builds; it does not run the program and is not a measured candidate. Runs are measured sequentially.}

\textbf{Renders and stage times.}
Each measured run's report also lists its renders and its mean time per stage and scene.
\abridged{The renders are lossless PNG files; the original program's renders, which quality is measured against, are also provided. A table holds each stage's mean time per run and scene, with the source file that defines the stages.}
\end{promptbox}

\subsection{\proj HPS prompt}
\label{apx:prompts:hps}

After the task description, the HPS prompt continues as follows.

\begin{promptbox}
\textbf{How the work is organized.}
The work proceeds in rounds.
In each round you write one \textbf{hyperprogram}: a commit that changes the program and declares up to 10 tunable parameters.
You check it, submit it, and end your turn.
While your turn is over, the harness benchmarks 30 trials on \pph{device}, a trial being one assignment of values to a hyperprogram's parameters.
It then resumes you with a message that round N's results are ready.
Then you write the next hyperprogram.

One round corresponds to the creation of one hyperprogram.
Benchmark results arrive only between rounds, so there is nothing to wait for or poll within a turn.

\textbf{Hyperprograms.}
A hyperprogram is a commit whose tree holds your program edits and, at the repository root, a file \path{hyperparameters.json} declaring its parameters.
A parameter is one entry of this file: a name the harness replaces in the source with a value.
{\footnotesize
\begin{verbatim}
[
  {"name": "hp_tile_size", "type": "int", "low": 4, "high": 16,
   "step": 4, "default": 8, "files": ["src/shaders/my_pass.comp"]},
  {"name": "hp_my_pass_variant", "type": "categorical",
   "options": ["0", "1", "2"], "default": "0",
   "files": ["src/shaders/my_pass.comp", "src/Renderer.cpp"]}
]
\end{verbatim}
}
Each \texttt{name} is written into the source in place of the literal it replaces, for example \texttt{const int TILE = hp\_tile\_size;}.
Before every build the harness replaces each whole-word occurrence of the name with the trial's value.
\begin{itemize}
\item \texttt{type} is \texttt{int}, \texttt{float}, \texttt{categorical} or \texttt{fixed} (see below).
\item An \texttt{int} or \texttt{float} takes \texttt{low} and \texttt{high} (inclusive), and optionally \texttt{step} or \texttt{"log": true} (not both). An \texttt{int} value is written as a whole number. A \texttt{float} value is written as a decimal that always has a point or an exponent, such as \texttt{2.0} or \texttt{0.125}, with no suffix.
\item A \texttt{categorical} takes \texttt{options}: at least two distinct strings. An option is source text, pasted in verbatim. Do not put backslashes in option text.
\item \texttt{default} is required and must be in range. Trial 0 of every hyperprogram is built with the defaults.
\item \texttt{files} lists every file the name appears in. The name is also replaced in any other file your commit changed, so pick a distinctive name that occurs nowhere else, such as one starting with \texttt{hp\_}.
\item No other keys are allowed. You can declare at most 10 tunable parameters for each hyperprogram.
\end{itemize}

A hyperprogram's declaration is fixed once you submit it.
To change its code, its parameters or their ranges, submit a new hyperprogram.
To limit which trials an earlier hyperprogram may still receive, revise it (see below).

\emph{Keep a parameter's name when you reuse it.}
The optimizer carries what it learned about a parameter from one hyperprogram to the next only through the parameter's name.
When a new hyperprogram reuses a parameter from an earlier one, keep its name, its type and the meaning of its values: the same units, and each categorical option selecting the same code path as before.
You may widen or narrow its range.
Give a genuinely new parameter a name no earlier hyperprogram used, and never give an old name to something different.

\emph{Lock a parameter you have settled.}
When you settle on a value for a parameter from an earlier hyperprogram, you can keep it in your declaration as fixed instead of tunable:
{\footnotesize
\begin{verbatim}
{"name": "hp_rr_max", "type": "fixed", "value": 1,
 "files": ["src/shaders/rank.comp"]}
\end{verbatim}
}
A fixed parameter is substituted like any other and does not count toward the limit of 10 tunable parameters.
It tells the optimizer which value this hyperprogram uses, so what it learned about that parameter still applies.
A fixed parameter must reuse the name of a parameter an earlier hyperprogram declared; a new constant is simply written into the source.

Locking is not a commitment.
A later hyperprogram may make the parameter tunable again, give it a different range, or drop it altogether.
Earlier parameters, fixed or tunable, never oblige you to keep the code around them.
When a parameter, or the code it controls, gets in the way of a better idea, remove it and restructure the code freely.

\emph{Revise earlier hyperprograms.}
Earlier hyperprograms keep receiving trials in every round.
To change which trials the optimizer may still give one of them, add \path{revisions.json} at the repository root of your new hyperprogram's commit.
The file is a JSON list with one entry per earlier hyperprogram you revise:
{\footnotesize
\begin{verbatim}
[
  {"hyperprogram": 3, "retire": true},
  {"hyperprogram": 5, "parameters": [
    {"name": "hp_tile_size", "type": "fixed", "value": 8},
    {"name": "hp_radius", "low": 2.0, "high": 6.0},
    {"name": "hp_my_pass_variant", "options": ["0", "2"]},
    {"name": "hp_rr_max", "restore": true}
  ]},
  {"hyperprogram": 4, "retire": false}
]
\end{verbatim}
}
\begin{itemize}
\item \texttt{hyperprogram} is the earlier hyperprogram's id, the number its submission gave it.
\item \texttt{"retire": true} stops all further trials of that hyperprogram. \texttt{"retire": false} lets the optimizer pick from a retired hyperprogram again.
\item Each entry of \texttt{parameters} names a parameter that hyperprogram declared as tunable, in exactly one of four forms. \texttt{"type": "fixed"} with a \texttt{value} keeps the parameter at that value in its future trials. \texttt{low} and \texttt{high} narrow a numeric parameter's range. \texttt{options} narrows a categorical parameter to a subset of at least two of its options. \texttt{"restore": true} returns the parameter to its original declaration.
\item Every value and range must fit the parameter's original declaration in that hyperprogram. A revision can narrow a range but never widen it; to try values outside it, declare the parameter again in a new hyperprogram.
\item A parameter entry is measured against the original declaration, not against the last revision, and it replaces any earlier revision of the same parameter. A parameter you do not mention keeps its current revision.
\end{itemize}
Use a revision when a region of an earlier hyperprogram keeps failing or is not worth more trials.
Retire a hyperprogram a later one has superseded, fix a parameter whose best value is settled, or narrow away the options and ranges that crash or only lose quality.
Revisions apply to the trials the optimizer creates from that round on.

A revision never changes the past.
Trials already benchmarked keep their parameter values and their results, they stay in every results file, and they still count toward your score, a retired hyperprogram's included.
Fixing a parameter in a revision differs from fixing it in a new hyperprogram's declaration: a revision changes no code and only limits the values of an earlier hyperprogram's future trials, while a fixed parameter in your declaration belongs to the new hyperprogram's code.

\emph{Exclude parameter combinations that fail.}
When some combination of parameter values fails to build or crashes, add \path{constraints.py} at the repository root of your new hyperprogram's commit.
It defines one function, and the optimizer never creates a trial that the function rejects:
{\footnotesize
\begin{verbatim}
def is_valid(hyperprogram: int, params: dict) -> bool:
    # In hyperprogram 12, hp_tile_size 32 with variant 2 overflows
    # shared memory and fails to build. Other hyperprograms with these
    # parameters build fine, so the rule checks the id.
    if (
        hyperprogram == 12
        and params.get("hp_tile_size") == 32
        and params.get("hp_my_pass_variant") == "2"
    ):
        return False
    return True
\end{verbatim}
}
\begin{itemize}
\item \texttt{hyperprogram} is a hyperprogram's id. \texttt{params} maps every parameter that hyperprogram declares, fixed ones included, to its value: a number for an \texttt{int} or \texttt{float} parameter, the option string for a categorical one. The function is called for every hyperprogram, so use \texttt{params.get} for a parameter that some hyperprograms lack.
\item Return \texttt{False} for invalid combinations that will fail or crash, and \texttt{True} for everything else. Put no other logic or code in the file.
\item The newest version you submitted stays in effect for every hyperprogram. To change the constraints, commit a new version; to drop them, commit one that always returns \texttt{True}.
\item The function must return \texttt{True} or \texttt{False} without raising, accept the new hyperprogram's defaults and requested trials, and finish within seconds.
\end{itemize}

\emph{Requested trials.}
You may add \path{requested_trials.json} at the repository root: a JSON list of at most 5 assignments, each an object mapping parameter names to values, such as \texttt{[\{"hp\_tile\_size": 16, "hp\_my\_pass\_variant": "2"\}]}.
Names you omit take their defaults.
These assignments are guaranteed to be benchmarked, in addition to the defaults.

\textbf{How trials are chosen and measured.}
Each round's 30 trials are: your new hyperprogram's defaults, its requested trials, and Sobol points over its parameters, 10 in all; then 20 chosen by Bayesian optimization to maximize the hypervolume across all hyperprograms.
Some of those 20 may therefore go to earlier hyperprograms, and earlier hyperprograms keep receiving trials in later rounds without being resubmitted.

\only{all conditions but \underline{\proj-No-SS}}{Each trial is benchmarked on 2 of the \pph{scene count} scenes, chosen at random.
The latency and quality of its other scenes are predicted by the optimizer's model from every measurement so far, and the trial's point (the \pph{scene count}-scene means) uses measured and predicted values together.
Measured values never change.
Predicted values can change from one round to the next as more trials are measured.}

\only{\underline{\proj-No-SS}}{Each trial is benchmarked on all \pph{scene count} scenes; its point is the \pph{scene count}-scene mean.}

\textbf{Results.}
\abridged{The prompt lists the files of the results folder, which is read-only and rewritten between rounds: a log of each round, every trial's parameter values, latency and quality per scene and on average, whether it is on the current Pareto front, the time of each rendering stage, each hyperprogram's diff and declaration, the log of revisions, and a lossless image of every render beside the original program's.}
Do not modify any images.

\textbf{Now.}
This is round 1.
No trials have been benchmarked yet; the round log records the original program's measurement.
Study the renderer, write your first hyperprogram, check it, submit it, and end your turn.
\end{promptbox}

Each later round opens with a message that the round's results are ready, the revisions and constraints that took effect, and this reminder:

\begin{promptbox}
Parameter names carry what the optimizer has learned from one hyperprogram to the next.
When you reuse a parameter, keep its name, its type, its units and the meaning of each option.
Give anything new or changed a name no earlier hyperprogram used, and never reuse an old name for something different.
\end{promptbox}

\clearpage
\section{Optimizations Found}
\label{sec:eval_optimizations}

\Tbl{tab:optimizations} lists representative optimizations that agents found in each application.

\begin{table}[ht]
    \caption{Representative optimizations the agents found. Latency change is relative to the program the change was applied to, from trial pairs that differ in one parameter or from consecutive baseline commits. $\Delta$JOD: quality change under ColorVideoVDP.}
    \label{tab:optimizations}
    \small
    \begin{tabular}{llrr}
        \toprule
        Application & Optimization & Latency & $\Delta$JOD \\
        \midrule
        \multicolumn{4}{l}{\emph{Lossless}} \\
        Quake 2 RTX & Refit acceleration structures instead of rebuilding & $-$4\% & 0.000 \\
        Quake 2 RTX & Trace the second bounce on rotating rows (1/4) & $-$4\% & $-$0.005 \\
        3DGS & Cull tiles by each splat's opacity-dependent footprint & $-$64\% & 0.000 \\
        3DGS & Blend in shared-memory batches; exit on opaque tiles & $-$23\% & 0.000 \\
        Godot & Draw near opaque surfaces first, cut-outs last & $-$14\% & $-$0.015 \\
        Godot & Stop shadow filtering when probe samples agree & $-$26\% & $-$0.011 \\
        Godot & Store shadow maps at 16 instead of 32 bits & $-$4\% & $-$0.003 \\
        \midrule
        \multicolumn{4}{l}{\emph{Lossy}} \\
        Quake 2 RTX & Render 75\% of the pixels, upscale temporally & $-$37\% & $-$0.77 \\
        Quake 2 RTX & Trace the first bounce on half the rows & $-$6\% & $-$0.25 \\
        Quake 2 RTX & One indirect bounce instead of two & $-$4 to $-$6\% & $-$0.03 to $-$0.06 \\
        Quake 2 RTX & One candidate light at bounce surfaces instead of 8 & $-$5\% & $-$0.05 \\
        Quake 2 RTX & Turn off bloom & $-$1 to $-$2\% & $-$0.04 to $-$0.08 \\
        3DGS & Render at 2/3 resolution, upsample, rescale blur & $-$22\% & $-$0.40 \\
        3DGS & Coarser shading in the periphery (foveation) & $-$16\% & $-$1.07 \\
        3DGS & Raise the per-splat opacity cutoff to 2/255 & $-$15\% & $-$0.06 \\
        3DGS & Shorten combined tile-and-depth sort keys to 32 bits & $-$17\% & $-$0.05 \\
        3DGS & Drop splats with tiny on-screen weight & $-$9\% & $-$0.08 \\
        3DGS & Truncate each Gaussian at 2.55 instead of 3 std.\ dev. & $-$5\% & $-$0.013 \\
        Godot & Drop specular lighting & $-$34\% & $-$0.04 \\
        Godot & Steeper foveated (variable-rate) shading & $-$19\% & $-$1.5 \\
        Godot & Render at 75\% resolution, upscale & $-$17\% & $-$1.68 \\
        Godot & Halve sun-shadow resolution & $-$12\% & $-$0.21 \\
        Godot & Single-sample shadow filtering for point lights & $-$10\% & $-$0.23 \\
        Godot & Cap multisample anti-aliasing at 2$\times$ & $-$7\% & $-$1.03 \\
        \bottomrule
    \end{tabular}
\end{table}
\clearpage
\section{$\beta$'s coefficient matrix}
\label{apx:mat}

The following is the matrix $X$ for \Eqn{eq:weights}.

\begin{equation}
    X = \begin{bmatrix}
     0 &  0 &  0 &  0 &  0 &  0 & -1 &  0 &  0 \\
     1 &  0 &  0 &  0 &  0 &  0 & -1 &  1 & -1 \\
     0 &  1 &  0 &  0 &  0 &  0 & -1 &  1 & -1 \\
     0 &  0 &  0 &  0 &  1 &  0 &  0 &  0 &  0 \\
     1 &  0 &  0 &  0 &  1 &  0 &  0 &  1 &  0 \\
     0 &  1 &  0 &  0 &  1 &  0 &  0 &  1 &  0 \\
     0 &  0 &  0 &  0 &  0 &  1 &  1 &  0 &  0 \\
     1 &  0 &  0 &  0 &  0 &  1 &  1 &  1 &  1 \\
     0 &  1 &  0 &  0 &  0 &  1 &  1 &  1 &  1 \\
     0 &  0 &  1 &  0 &  0 &  0 &  0 &  0 &  0 \\
     1 &  0 &  1 &  0 &  0 &  0 &  0 &  0 & -1 \\
     0 &  1 &  1 &  0 &  0 &  0 &  0 &  0 & -1 \\
     0 &  0 &  1 &  0 &  1 &  0 &  0 &  0 &  0 \\
     1 &  0 &  1 &  0 &  1 &  0 &  0 &  0 &  0 \\
     0 &  1 &  1 &  0 &  1 &  0 &  0 &  0 &  0 \\
     0 &  0 &  1 &  0 &  0 &  1 &  0 &  0 &  0 \\
     1 &  0 &  1 &  0 &  0 &  1 &  0 &  0 &  1 \\
     0 &  1 &  1 &  0 &  0 &  1 &  0 &  0 &  1 \\
     0 &  0 &  0 &  1 &  0 &  0 &  1 &  0 &  0 \\
     1 &  0 &  0 &  1 &  0 &  0 &  1 & -1 & -1 \\
     0 &  1 &  0 &  1 &  0 &  0 &  1 & -1 & -1 \\
     0 &  0 &  0 &  1 &  1 &  0 &  0 &  0 &  0 \\
     1 &  0 &  0 &  1 &  1 &  0 &  0 & -1 &  0 \\
     0 &  1 &  0 &  1 &  1 &  0 &  0 & -1 &  0 \\
     0 &  0 &  0 &  1 &  0 &  1 & -1 &  0 &  0 \\
     1 &  0 &  0 &  1 &  0 &  1 & -1 & -1 &  1 \\
     0 &  1 &  0 &  1 &  0 &  1 & -1 & -1 &  1
    \end{bmatrix}
\end{equation}

\clearpage
\section{Reference Scenes}
\label{apx:ref}

\begin{figure*}[h]
    \centering
    \begin{subfigure}{0.24\textwidth}
        \includegraphics[width=\linewidth]{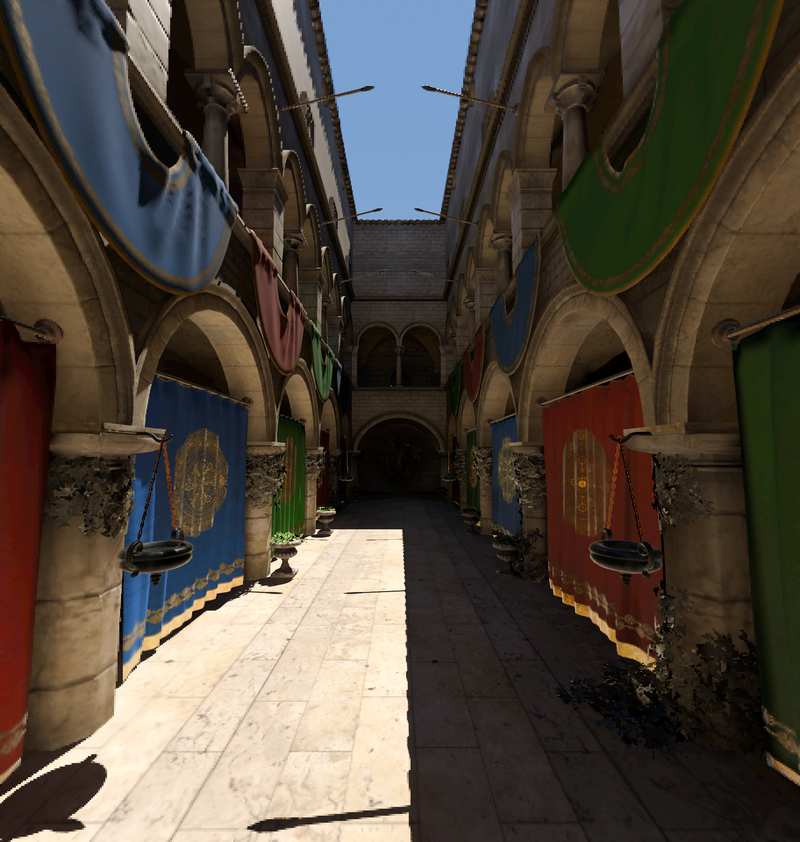}
        \caption{\citet{mcguire2017data}}
    \end{subfigure}\hfill
    \begin{subfigure}{0.24\textwidth}
        \includegraphics[width=\linewidth]{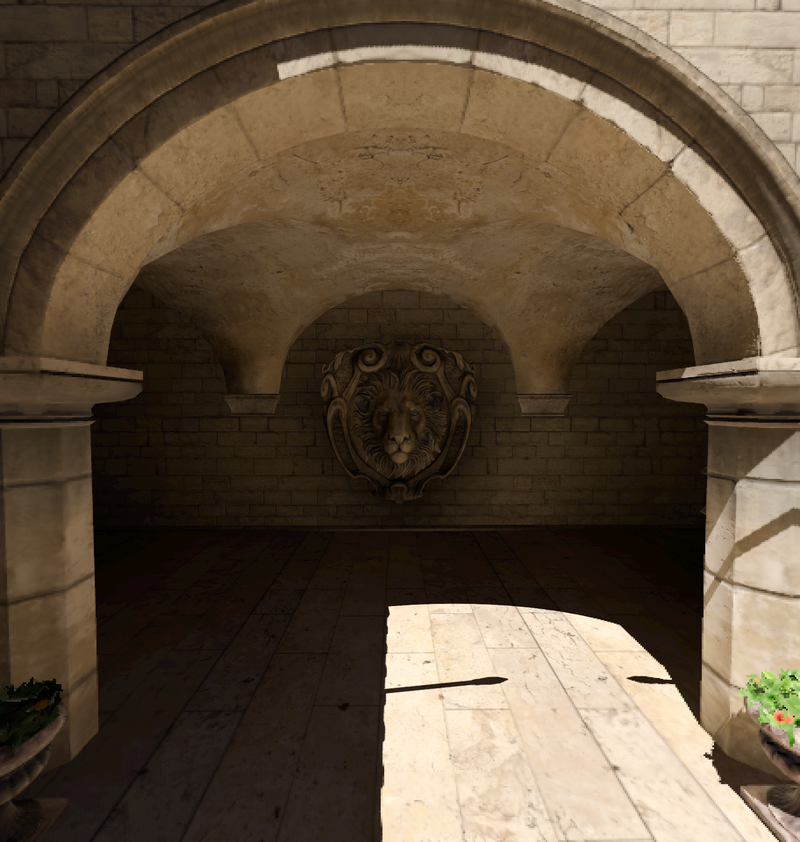}
        \caption{\citet{mcguire2017data}}
    \end{subfigure}\hfill
    \begin{subfigure}{0.24\textwidth}
        \includegraphics[width=\linewidth]{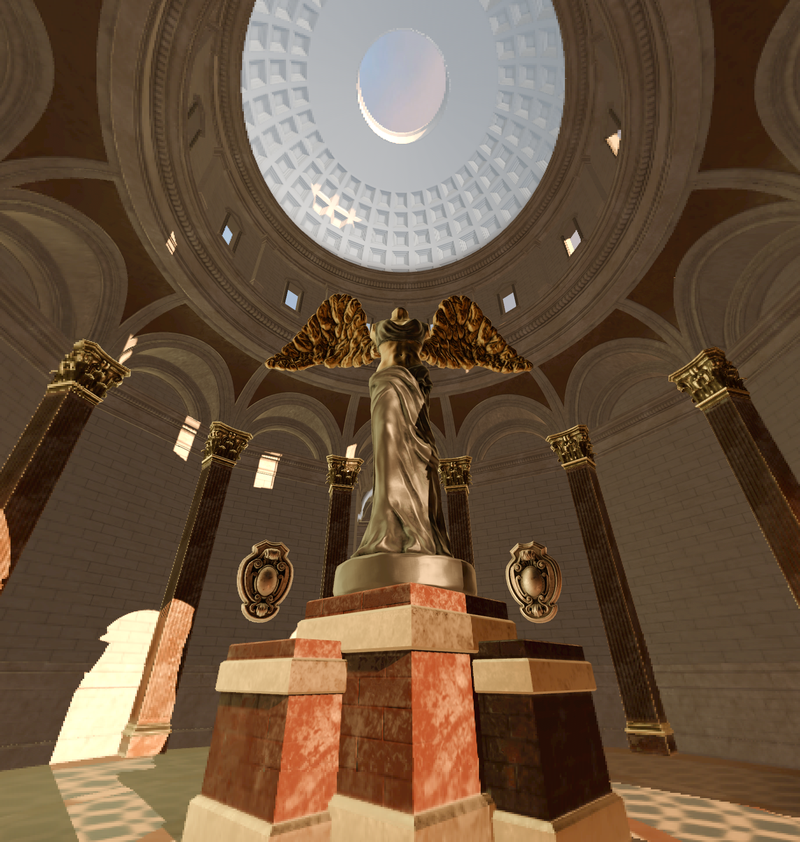}
        \caption{\citet{OrcaUE4SunTemple}}
    \end{subfigure}\hfill
    \begin{subfigure}{0.24\textwidth}
        \includegraphics[width=\linewidth]{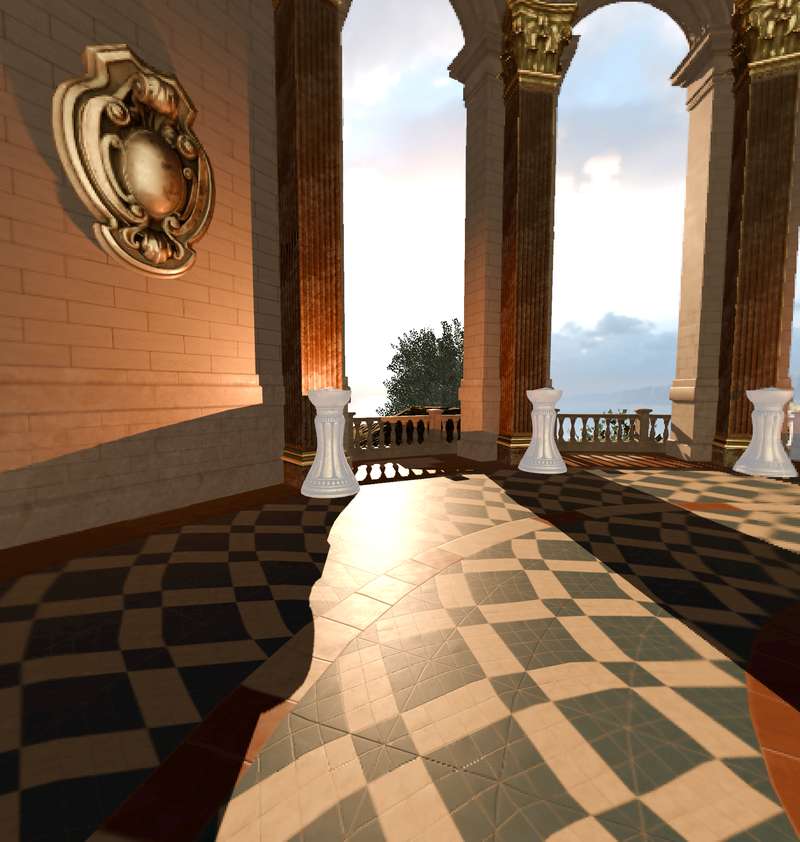}
        \caption{\citet{OrcaUE4SunTemple}}
    \end{subfigure}

    \par\medskip

    \begin{subfigure}{0.24\textwidth}
        \includegraphics[width=\linewidth]{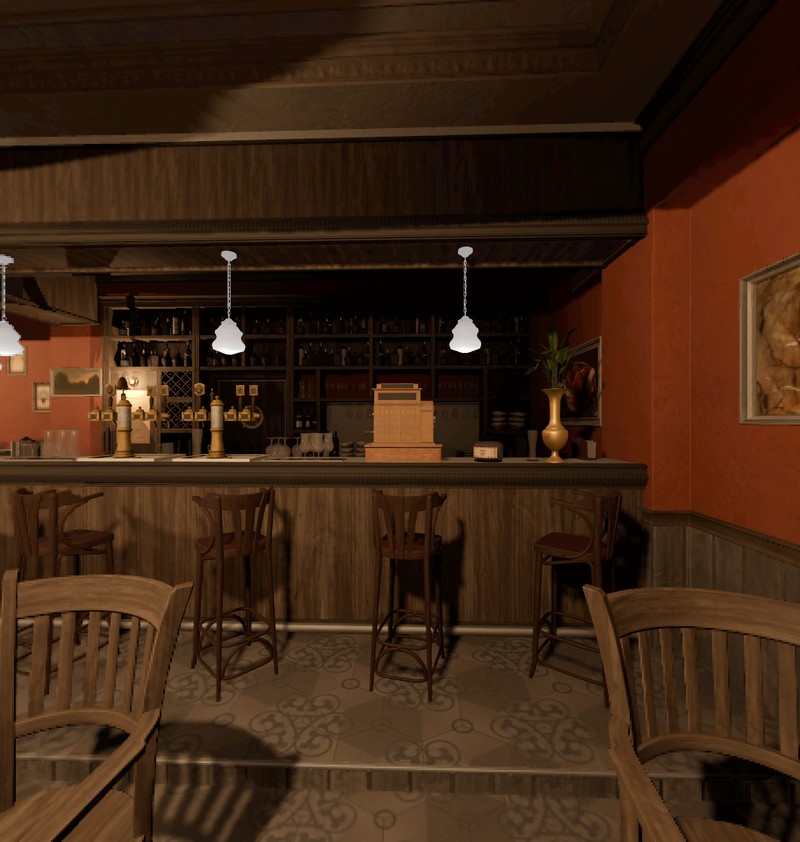}
        \caption{\citet{ORCAAmazonBistro}}
    \end{subfigure}\hfill
    \begin{subfigure}{0.24\textwidth}
        \includegraphics[width=\linewidth]{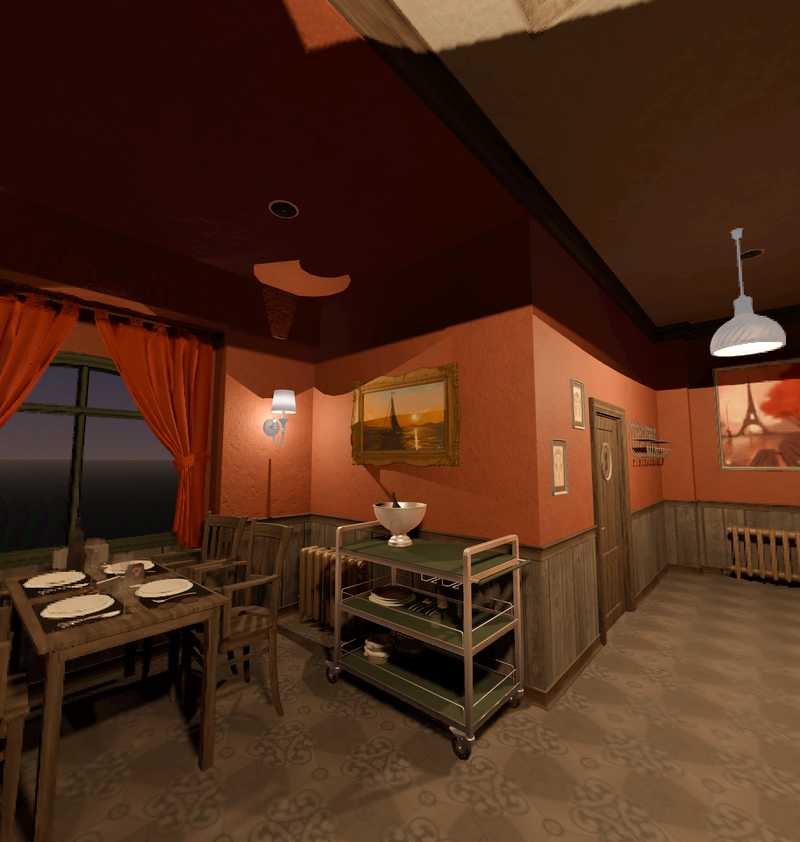}
        \caption{\citet{ORCAAmazonBistro}}
    \end{subfigure}\hfill
    \begin{subfigure}{0.24\textwidth}
        \includegraphics[width=\linewidth]{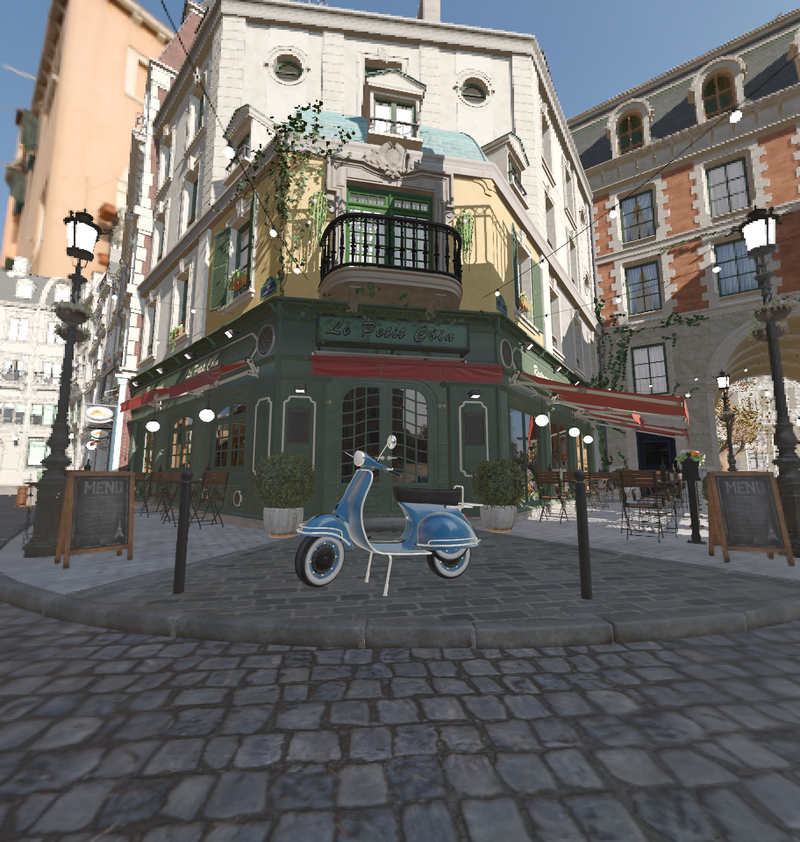}
        \caption{\citet{ORCAAmazonBistro}}
    \end{subfigure}\hfill
    \begin{subfigure}{0.24\textwidth}
        \includegraphics[width=\linewidth]{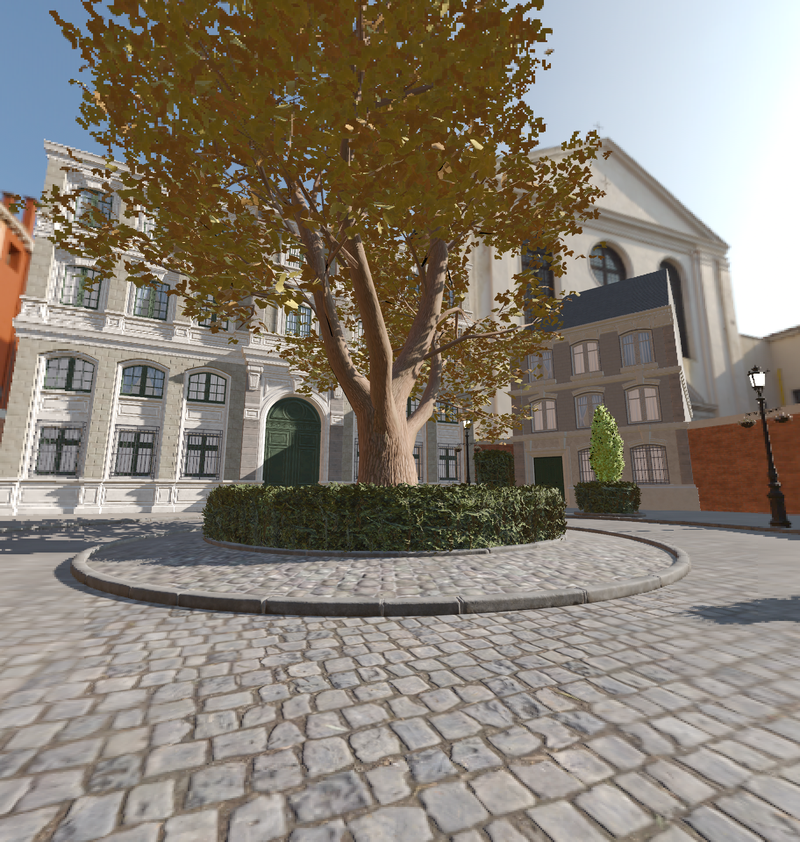}
        \caption{\citet{ORCAAmazonBistro}}
    \end{subfigure}

    \par\medskip

    \begin{subfigure}{0.24\textwidth}
        \includegraphics[width=\linewidth]{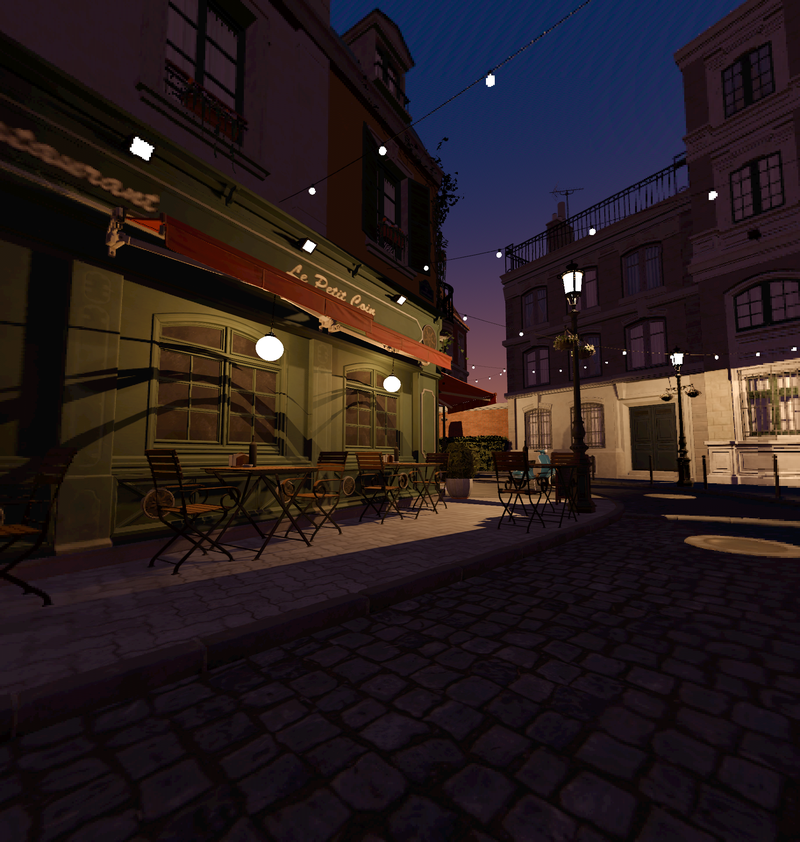}
        \caption{\citet{ORCAAmazonBistro}}
    \end{subfigure}\hspace{0.01\textwidth}
    \begin{subfigure}{0.24\textwidth}
        \includegraphics[width=\linewidth]{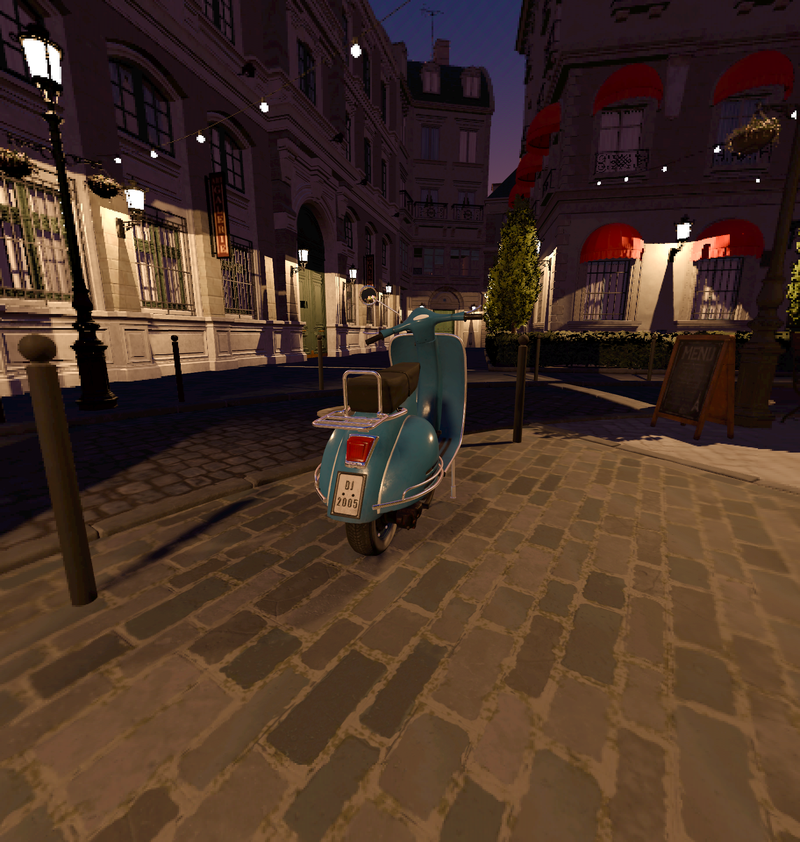}
        \caption{\citet{ORCAAmazonBistro}}
    \end{subfigure}

    \caption{Godot~\cite{godotengine_godot_2026} Reference Scenes}
\end{figure*}

\begin{figure*}[h]
    \centering
    \begin{subfigure}{0.24\textwidth}
        \includegraphics[width=\linewidth]{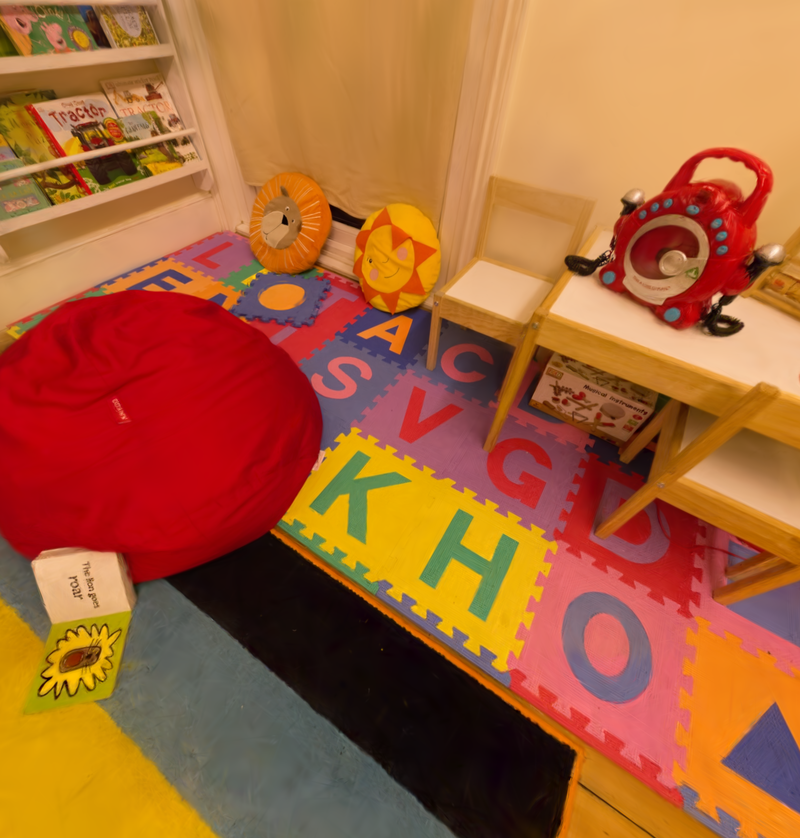}
    \end{subfigure}\hfill
    \begin{subfigure}{0.24\textwidth}
        \includegraphics[width=\linewidth]{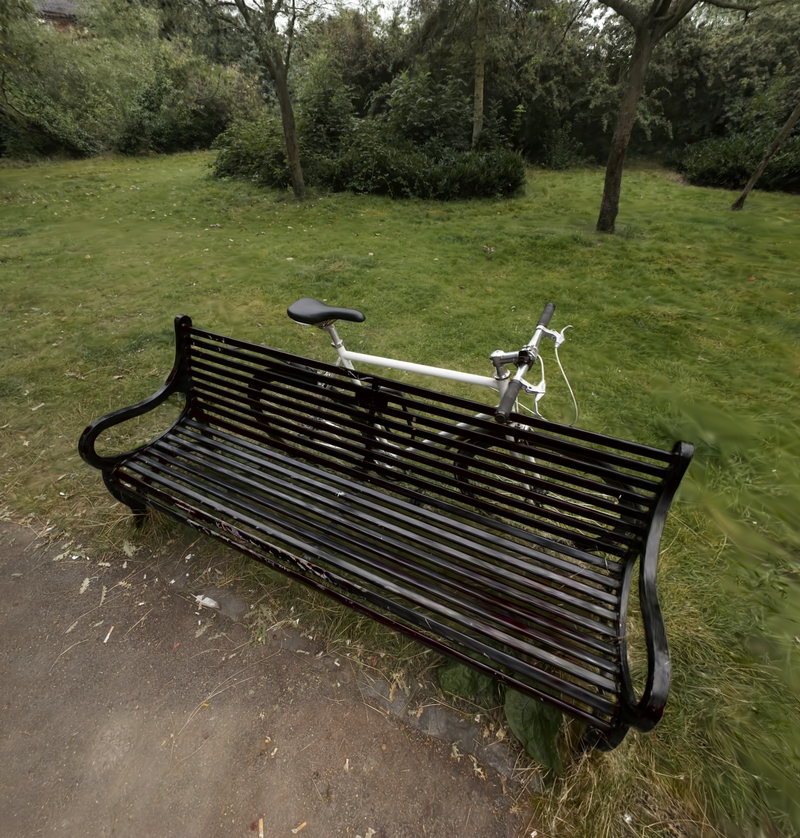}
    \end{subfigure}\hfill
    \begin{subfigure}{0.24\textwidth}
        \includegraphics[width=\linewidth]{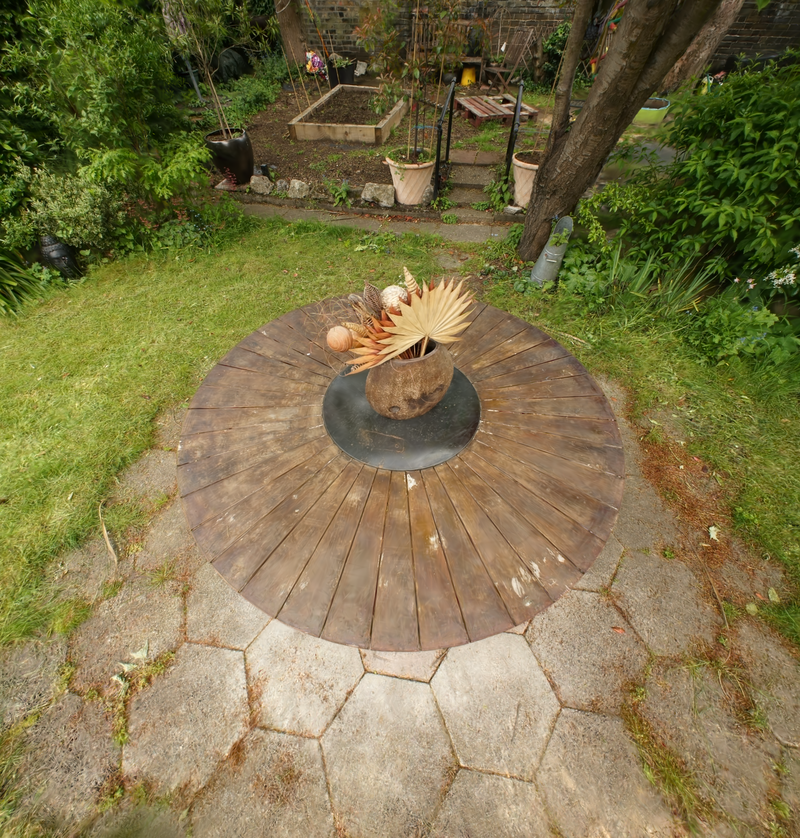}
    \end{subfigure}\hfill
    \begin{subfigure}{0.24\textwidth}
        \includegraphics[width=\linewidth]{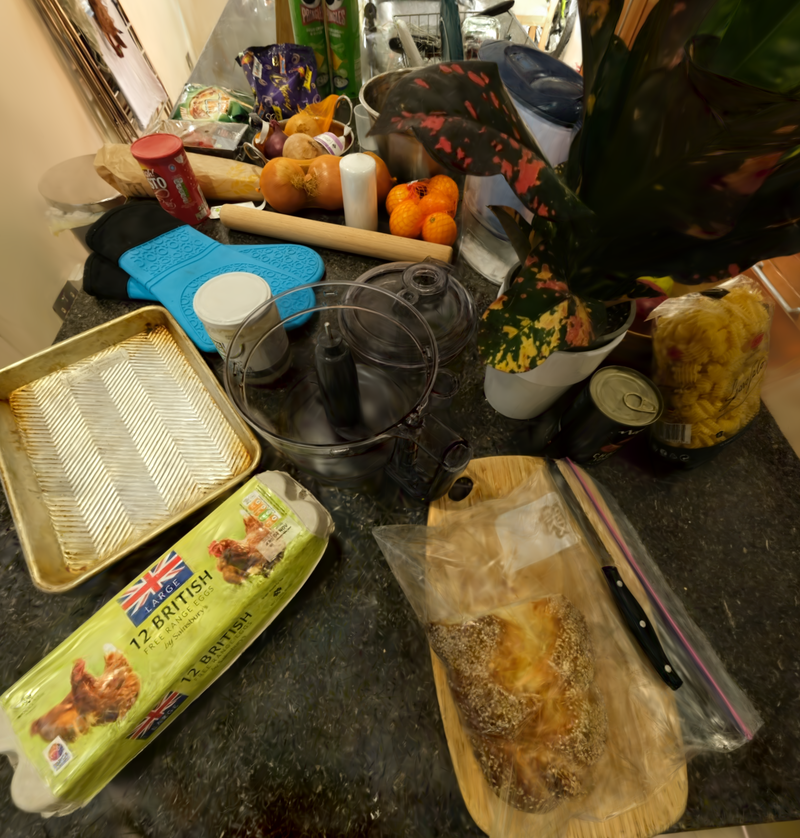}
    \end{subfigure}

    \par\medskip

    \begin{subfigure}{0.24\textwidth}
        \includegraphics[width=\linewidth]{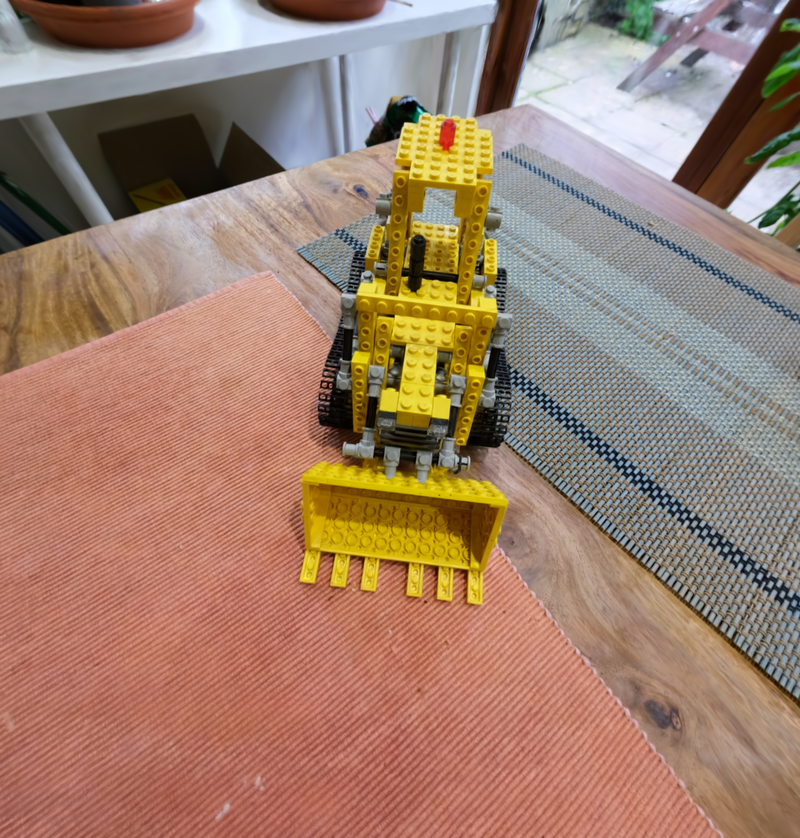}
    \end{subfigure}\hfill
    \begin{subfigure}{0.24\textwidth}
        \includegraphics[width=\linewidth]{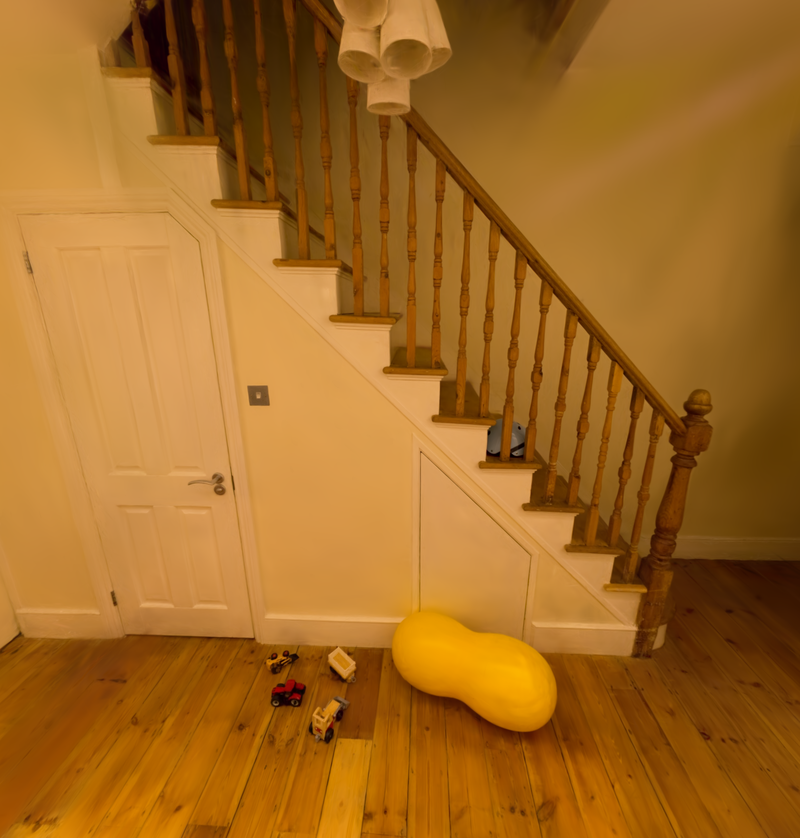}
    \end{subfigure}\hfill
    \begin{subfigure}{0.24\textwidth}
        \includegraphics[width=\linewidth]{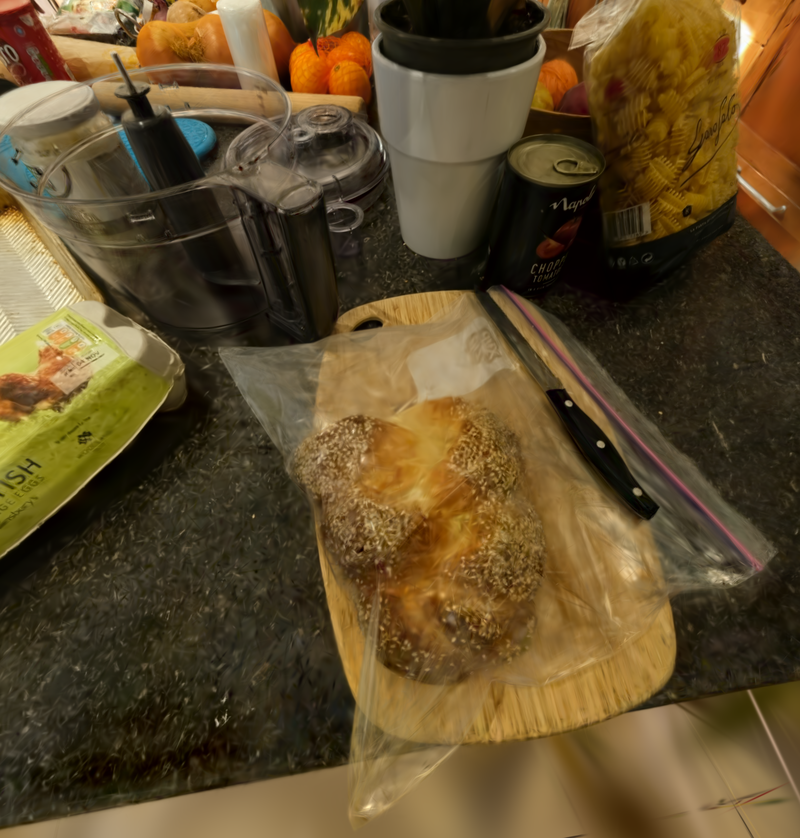}
    \end{subfigure}\hfill
    \begin{subfigure}{0.24\textwidth}
        \includegraphics[width=\linewidth]{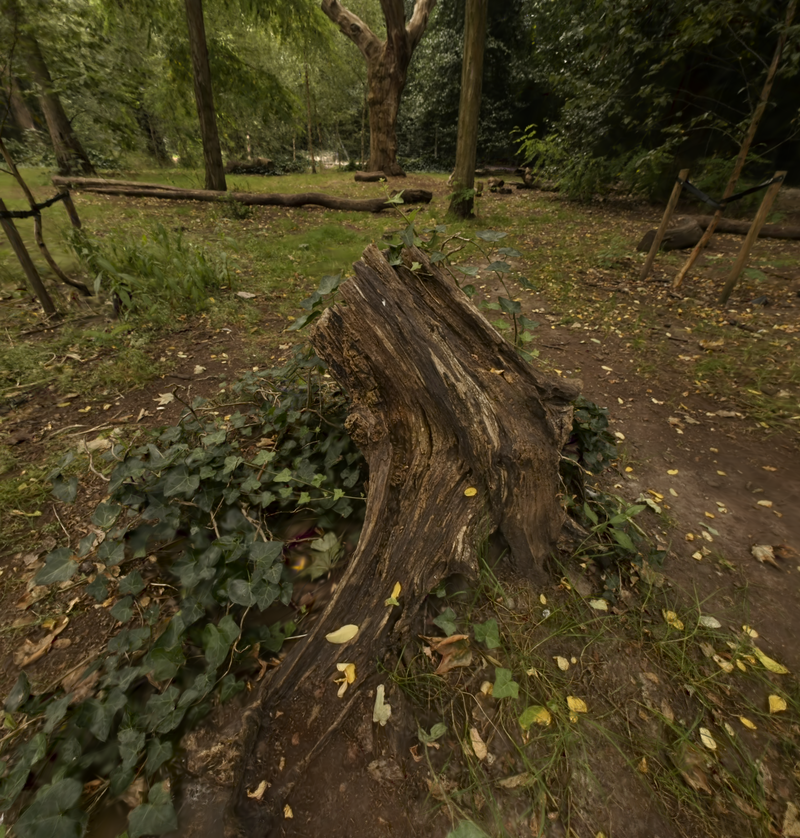}
    \end{subfigure}

    \par\medskip

    \begin{subfigure}{0.24\textwidth}
        \includegraphics[width=\linewidth]{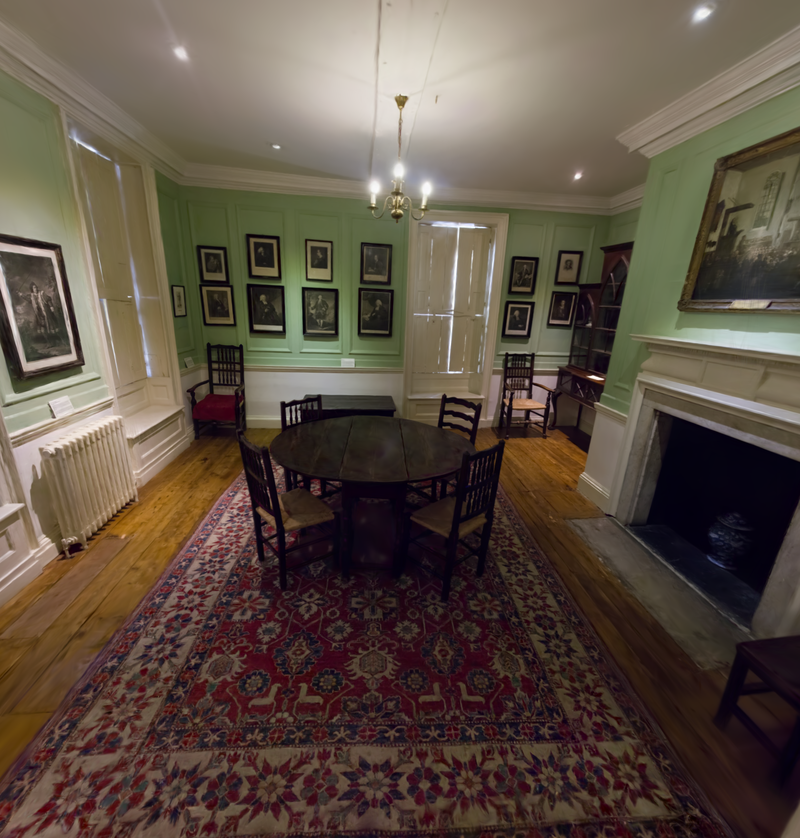}
    \end{subfigure}\hspace{0.01\textwidth}
    \begin{subfigure}{0.24\textwidth}
        \includegraphics[width=\linewidth]{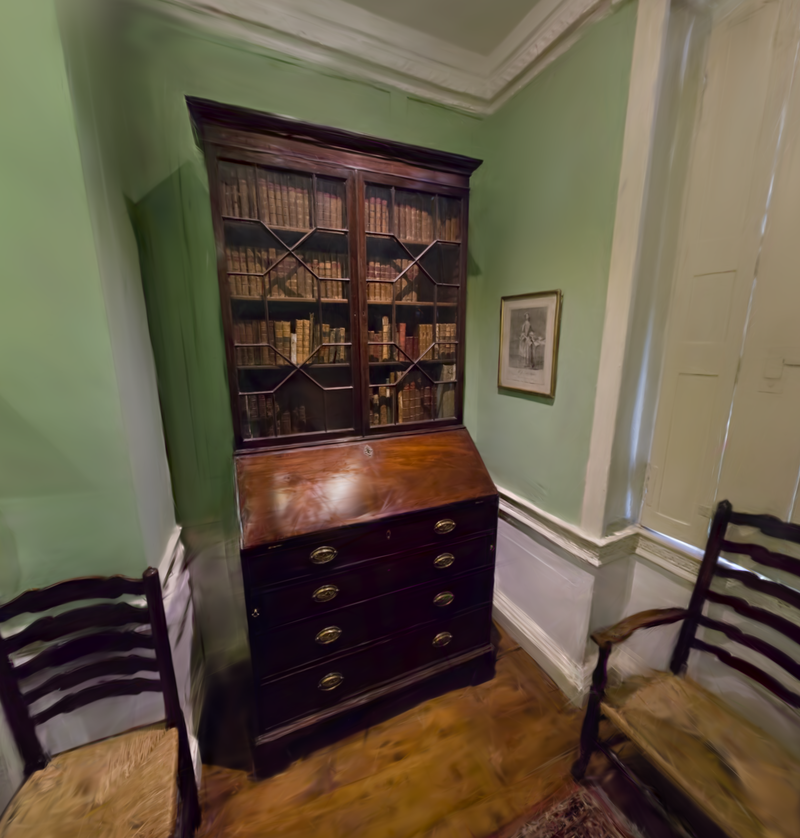}
    \end{subfigure}

    \caption{3DGS.cpp~\cite{3dgscpp} Reference Scenes}
\end{figure*}

\begin{figure*}[t]
    \centering
    \begin{subfigure}{0.32\textwidth}
        \includegraphics[width=\linewidth]{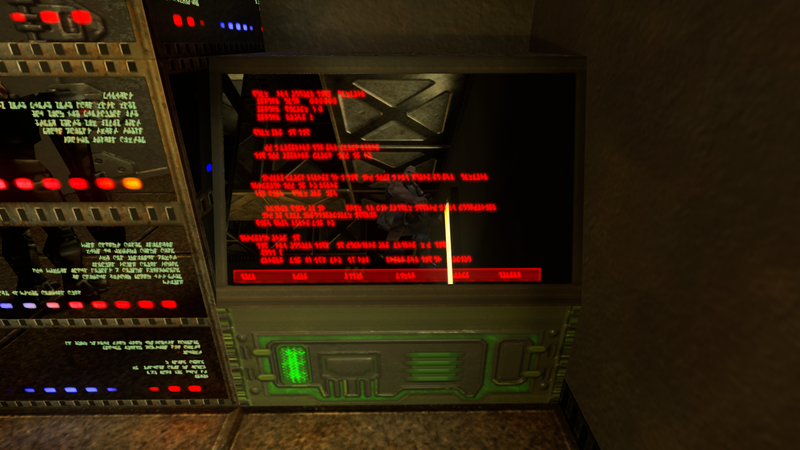}
    \end{subfigure}\hfill
    \begin{subfigure}{0.32\textwidth}
        \includegraphics[width=\linewidth]{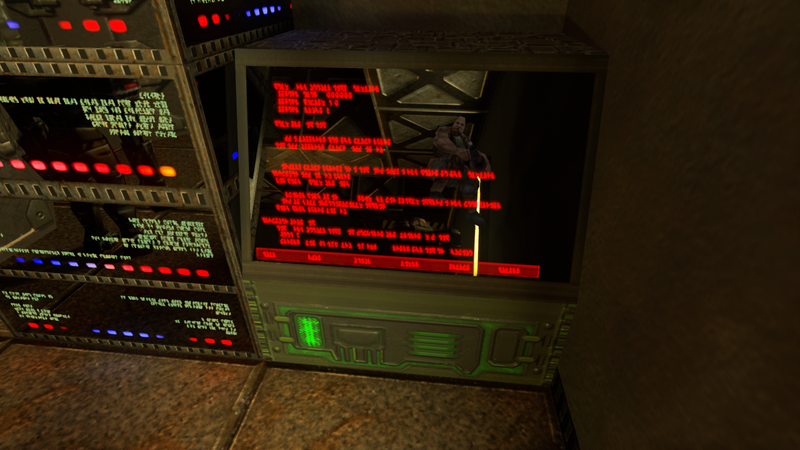}
    \end{subfigure}\hfill
    \begin{subfigure}{0.32\textwidth}
        \includegraphics[width=\linewidth]{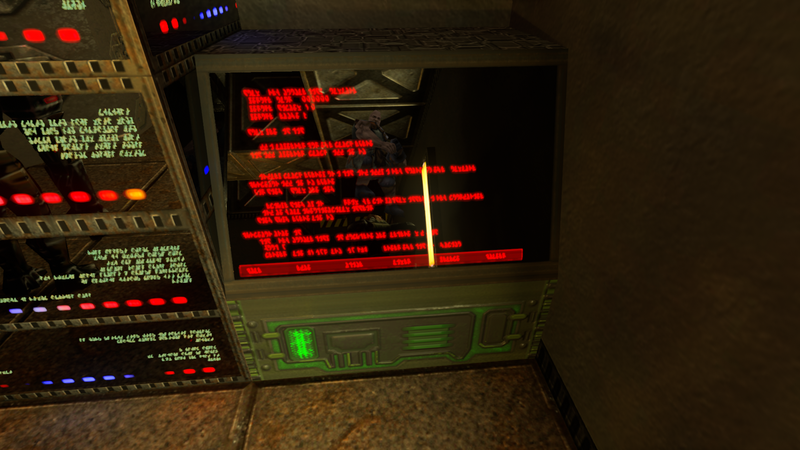}
    \end{subfigure}

    \par\medskip

    \begin{subfigure}{0.32\textwidth}
        \includegraphics[width=\linewidth]{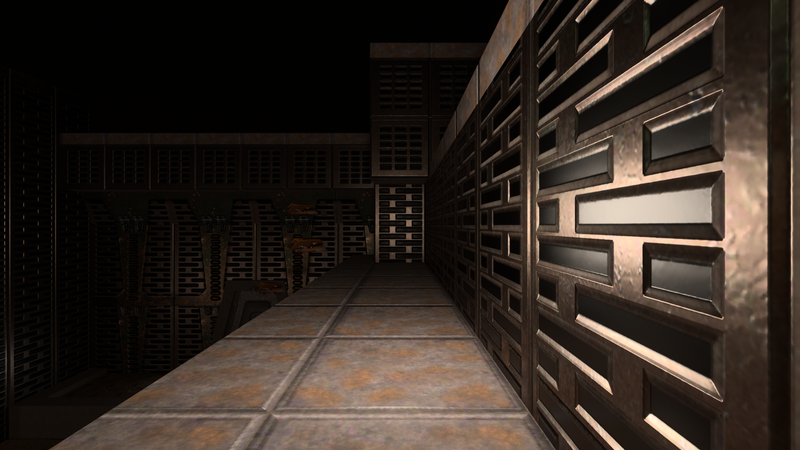}
    \end{subfigure}\hfill
    \begin{subfigure}{0.32\textwidth}
        \includegraphics[width=\linewidth]{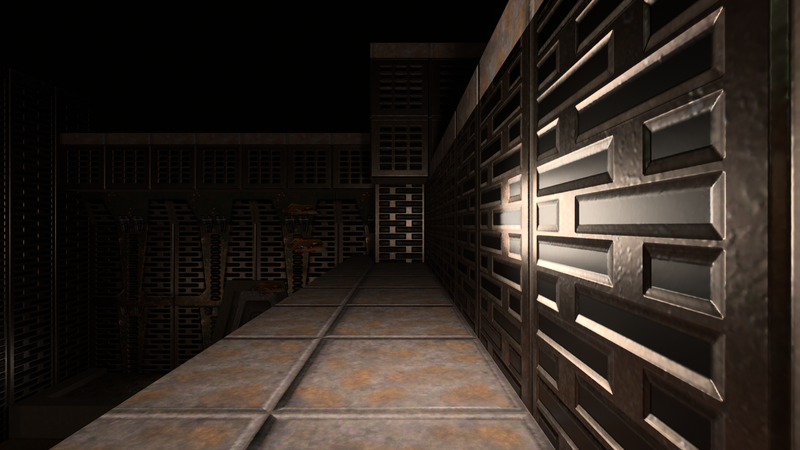}
    \end{subfigure}\hfill
    \begin{subfigure}{0.32\textwidth}
        \includegraphics[width=\linewidth]{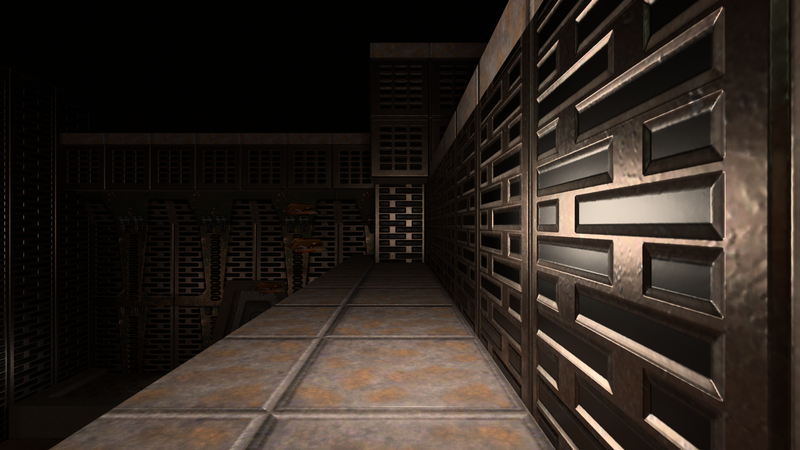}
    \end{subfigure}

    \par\medskip

    \begin{subfigure}{0.32\textwidth}
        \includegraphics[width=\linewidth]{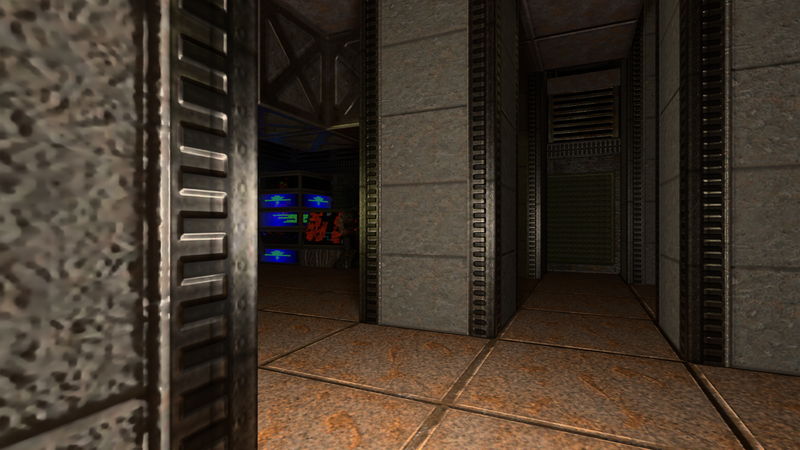}
    \end{subfigure}\hfill
    \begin{subfigure}{0.32\textwidth}
        \includegraphics[width=\linewidth]{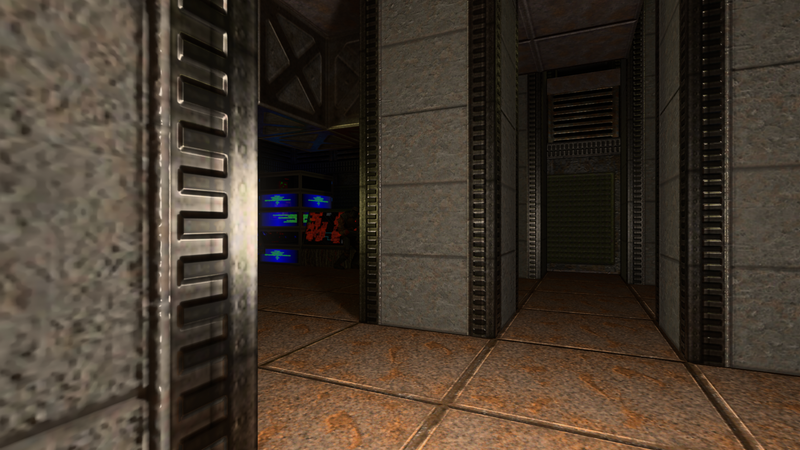}
    \end{subfigure}\hfill
    \begin{subfigure}{0.32\textwidth}
        \includegraphics[width=\linewidth]{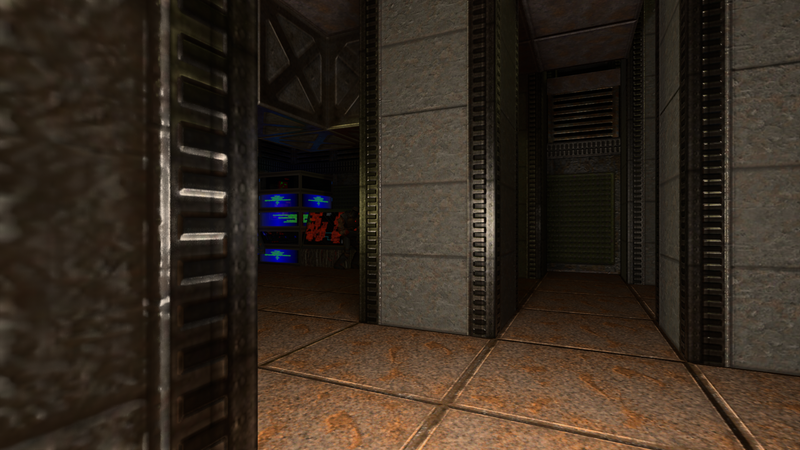}
    \end{subfigure}

    \par\medskip

    \begin{subfigure}{0.32\textwidth}
        \includegraphics[width=\linewidth]{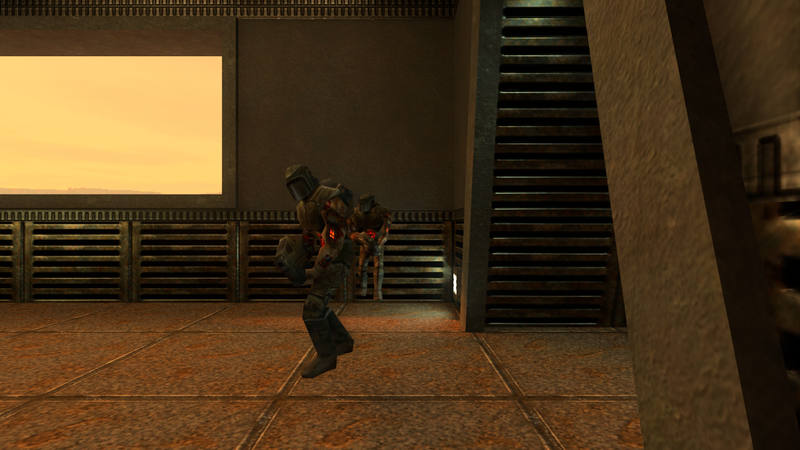}
    \end{subfigure}\hfill
    \begin{subfigure}{0.32\textwidth}
        \includegraphics[width=\linewidth]{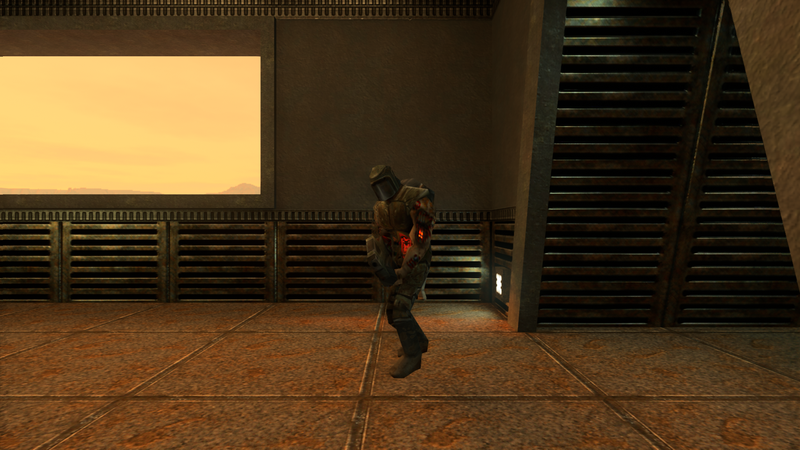}
    \end{subfigure}\hfill
    \begin{subfigure}{0.32\textwidth}
        \includegraphics[width=\linewidth]{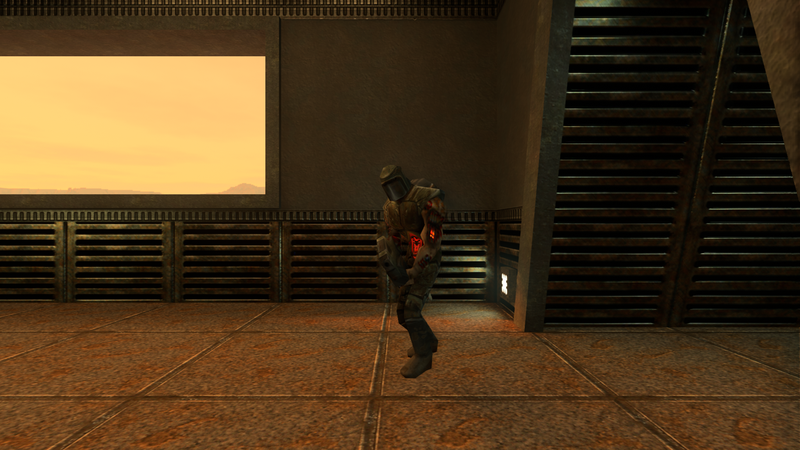}
    \end{subfigure}

    \par\medskip

    \begin{subfigure}{0.32\textwidth}
        \includegraphics[width=\linewidth]{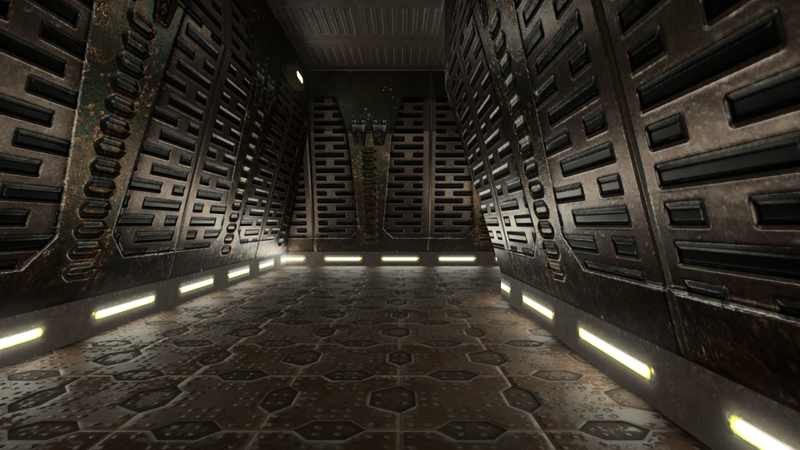}
    \end{subfigure}\hfill
    \begin{subfigure}{0.32\textwidth}
        \includegraphics[width=\linewidth]{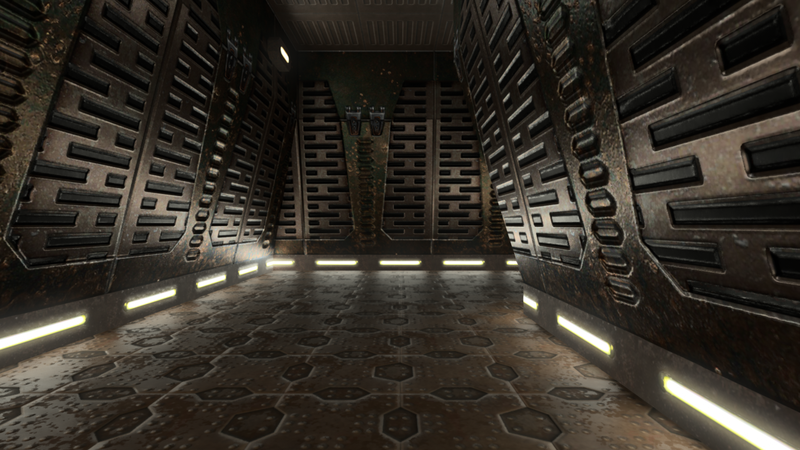}
    \end{subfigure}\hfill
    \begin{subfigure}{0.32\textwidth}
        \includegraphics[width=\linewidth]{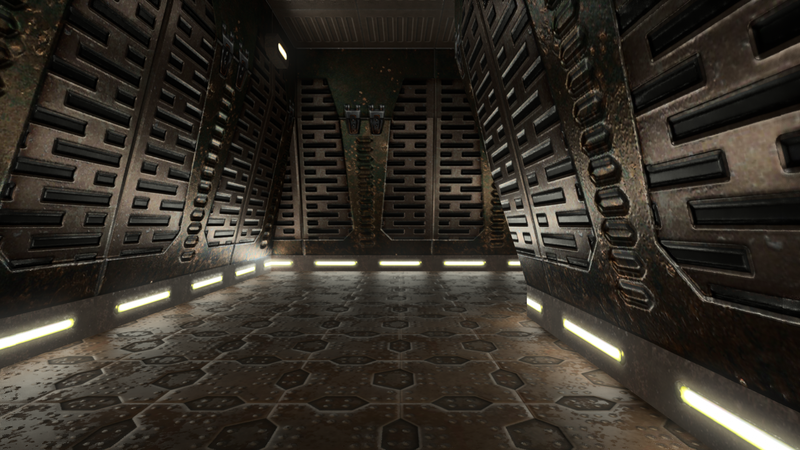}
    \end{subfigure}

    \caption{Quake 2 RTX scenes}
\end{figure*}

\clearpage
\section{Predicted vs Measured Cost vs Hypervolume}
\label{apx:curves}

\begin{figure}
    \begin{subfigure}[b]{0.32\textwidth}
        \includegraphics[width=\textwidth]{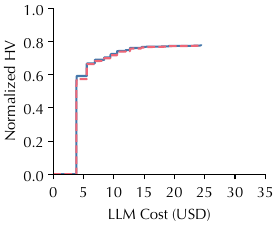}
        \caption{Godot}
    \end{subfigure}
    \begin{subfigure}[b]{0.32\textwidth}
        \includegraphics[width=\textwidth]{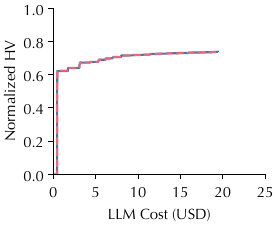}
        \caption{Q2RTX}
    \end{subfigure}
    \begin{subfigure}[b]{0.32\textwidth}
        \includegraphics[width=\textwidth]{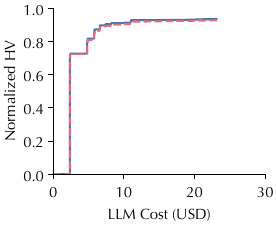}
        \caption{3DGS}
    \end{subfigure}
    \caption{Dashed lines are predicted normalized hypervolume values, according to our TabPFN proxy model. Blue solid line is the actual measured hypervolume, post-run.}
    \label{fig:hvpred}
\end{figure}

Our CPS samples only two input scenes for each program and predicts the latency and quality of remaining scenes to generate Pareto programs (\Sect{sec:impl:cps}).
We show that this strategy predicts the hypervolume accurately.
The red dash lines in \Fig{fig:hvpred} show the predicted hypervolume using our approach, and the blue lines represent the true, measured hypervolume using the same set of programs underlying the red lines and renders every input scene for each program.
On average, the prediction is within 0.0025 normalized unit from the actual measurement at the same LLM cost.

\end{document}